\documentclass[a4paper,10pt,twoside,journal]{article}

\usepackage{geometry}
\advance\oddsidemargin by -1in
\advance\evensidemargin by -1in
\advance\headsep by 2.8mm
\def\BibTeX{{\rm B\kern-.05em{\sc i\kern-.025em b}\kern-.08em
    T\kern-.1667em\lower.7ex\hbox{E}\kern-.125emX}}

\usepackage[normalem]{ulem}

\providecommand{\keywords}[1]{\textbf{\textit{Index terms---}} #1}

\usepackage[T1]{fontenc}

\usepackage{anyfontsize} %

\usepackage{colortbl}   
\usepackage{xcolor}     

\usepackage{tabularx}
\usepackage{amsmath,amssymb}
\usepackage{graphicx}

\usepackage{braket}

\usepackage{tikz}
\usetikzlibrary{quantikz2}
\usetikzlibrary{positioning,fit}
\usepackage{mathtools}
\usetikzlibrary{arrows.meta}

\usepackage{caption}
\usepackage{subcaption}
\usepackage{multirow}

\usepackage{pgfplots}
\pgfplotsset{compat=1.18}
\usepgfplotslibrary{groupplots}
\usepackage{pgfplotstable}

\usepackage{comment}
\usepackage{booktabs}
\usepackage{placeins}

\usepackage{graphicx}
\usepackage{braket}
\usepackage{todonotes}
\usepackage{amsfonts, amssymb}
\usepackage{comment}
\usepackage{pgfplots}
\usepackage{multirow}
\usepackage{array}

\usepackage[utf8]{inputenc}
\usepackage{authblk}      
\usepackage{orcidlink}    
\usepackage{hyperref}

\title{Curriculum Learning-Based Agent for Approximate Quantum State Preparation}
\author{Marco Mordacci \orcidlink{0009-0001-1955-7197}$^{1,*}$}
\author{Michele Amoretti \orcidlink{0000-0002-6046-1904}$^{1}$}

\affil{\parbox{\textwidth}{\centering
$^1$Quantum Software Laboratory, University of Parma, Parco Area delle Scienze, 181/A, Parma, 43124, Italy.\\
{\upshape(\url{https://www.qslab.unipr.it/})}\\
$^*$Corresponding author: Marco Mordacci, {\upshape\href{mailto:marco.mordacci1@unipr.it}{marco.mordacci1@unipr.it}}
}}

\begin{document}
\maketitle

\begin{abstract}
In this work, a quantum architecture search framework for approximate quantum state preparation (QSP) is proposed. QSP is a challenging task, since the search space grows exponentially with the number of qubits, making the identification of the optimal circuit non-trivial. To address this problem, curriculum learning and reinforcement learning are employed through an agent based on proximal policy optimization and an actor-critic architecture. The objective of the agent is to identify an approximation of $10^{-2}$ of the target state while simultaneously minimizing the number of gates used. At each step, the agent appends a new gate to the circuit and recomputes the fidelity between the approximated state and the target state. Various experiments were conducted on predefined quantum states, specifically W and Dicke$_2$ states, and on randomly generated states.


\end{abstract}



\section{Introduction}\label{intro}
Quantum computing offers significant potential for solving certain information processing problems that are considered infeasible for classical computers. An important step in many fields is Quantum State Preparation (QSP) to efficiently prepare an initial quantum state. QSP plays a crucial role in quantum machine learning~\cite{biamonte2017quantum,rath2024quantum}, Hamiltonian simulation~\cite{low2017optimal,berry2018improved}, algorithms for solving systems of linear equations~\cite{harrow2009quantum,bravo2023variational}, and quantum chemistry~\cite{fomichev2024initial}.

Given a target state $\ket{\psi} = \sum_{i=0}^{2^n-1}a_i\ket{i}$ and the starting state $\ket{0}^{\otimes n}$, QSP aims to find a unitary operator $U$ such that $\ket{\psi} = U\ket{0}^{\otimes n}$, where $\ket{0}^{\otimes n}$ denotes the $n$-qubit initial state. QSP can also be formulated in an approximate setting, where the objective is to construct a state that approximates the target within a given tolerance $\epsilon$, according to a chosen distance metric.

The study of QSP without the use of ancillary qubits began in 2002, when Grover and Rudolph~\cite{grover2002creating} proposed an algorithm with a depth upper bound of $O(n2^n)$. 
Later, Bergholm et al.~\cite{bergholm2005quantum} derived an upper bound of $2^{n+1} - 2n -2$ for the number of CNOT with a circuit depth of order $O(2^n)$. In 2011, building upon the universal gate decomposition introduced in~\cite{mottonen2006decompositions}, the number of CNOTs further decreased to $\frac{23}{24}2^n - 2^{(n/2)+1} + \frac{5}{3}$ for even $n$ and to $\frac{115}{96}2^n$ for odd $n$~\cite{plesch2011quantum}. 
Subsequently, three decompositions of arbitrary isometries into a sequence of single-qubit gates and CNOTs, close to the theoretical lower bound, were proposed in 2016~\cite{iten2016quantum}. These constructions are based on QSP algorithms for the systematic synthesis of isometries.
 
In~\cite{niemann2016logic}, a methodology was derived to synthesize a circuit capable of generating any desired $n$-qubit quantum state with $n$ Hadamard gates, $2^{n+1} + 3(n-1) - 4$ CNOTs, and $2^{n+1} - 2$ rotations. In 2019, Zhao et al. proposed a QSP algorithm based on quantum phase estimation~\cite{zhao2019state}. Furthermore, uniform QSP based on binary decision diagrams is studied in~\cite{mozafari2020automatic,hong2026advancing}.
Finally, in~\cite{ramacciotti2024simple,mao2024toward}, algorithms for sparse quantum state preparation were proposed. This is particularly relevant since many interesting quantum states are sparse, including $W$ states and Dicke states.

The research on QSP based on ancillae started with Zhang et al.~\cite{zhang2021generic}, who proposed a circuit capable of generating the target state with a depth of order $O(n^2)$ while requiring $O(2^{2n})$ ancillary qubits, albeit with a limited success probability. Subsequently, in ~\cite{rosenthal2021query}, the authors achieved a circuit depth of $O(n)$ at the cost of using $O(n2^n)$ ancillary qubits. In 2022, Zhang et al. presented another QSP circuit of depth $O(n)$ using $\Theta(2^n)$ ancillary qubits. 
Furthermore, the asymptotically optimal space-time trade-off bounds were found by Sun et al.~\cite{sun2023asymptotically} with depth $\tilde{O}(\frac{2^n}{m+n}+n)$ and width $O(2^n)$. 

QSP can also be formulated in an approximate setting. In the approximate case, the goal is to prepare a state $\ket{\psi}$ that approximates the target state within a given error tolerance $\epsilon$, according to a chosen distance metric. 
Methods based on variational quantum circuits (VQCs)~\cite{benedetti2019parameterized} were proposed~\cite{hai2023variational,wang2023robuststate}. A VQC is a quantum circuit composed of a set of rotations whose angles are trained by an optimization process based on classical gradient descent.

QSP can also be formulated in an approximate setting. In the approximate case, the goal is to prepare a state $\ket{\psi}$ that approximates the target state within a given error tolerance $\epsilon$, according to a chosen distance metric. 
In the approximate case, methods based on variational quantum circuits (VQCs)~\cite{benedetti2019parameterized} were proposed~\cite{hai2023variational}. A VQC is a quantum circuit composed of a set of rotations whose angles are trained by an optimization process based on classical gradient descent.
VQCs were also used to study the optimal number of T gates to approximate an arbitrary quantum state~\cite{gosset2026quantum}.
Tensor network techniques were combined with variational optimization to prepare high-dimensional multivariate functions~\cite{ballarin2511efficient}.
Araujo et al.~\cite{araujo2021divide} proposed a divide-and-conquer strategy to obtain an exponential speedup in the encoding process. 
In 2025, Rofougaran et al.~\cite{rofougaran2025encoding} provided an algorithm to encode proteins as quantum states, and Belli et al.~\cite{belli2025,mordacci2025quantum} proposed a method based on the standard recursive block basis~\cite{belli2024,Belli_2026} to prepare an arbitrary quantum state.  

Another important research direction is Quantum Architecture Search (QAS)~\cite{Martyniuk_2024}, which encompasses a broad class of techniques aimed at automating the design of optimal parameterized quantum circuits (PQCs). The manual design of PQCs is a non-trivial task since the principles that determine why a circuit architecture performs well for a given application are still not fully understood and remain an active area of research. For instance, in quantum machine learning, predefined architectures are used~\cite{Leone_2024}; however, understanding why certain circuit structures outperform others and the relationship between circuit topology, expressibility, trainability, and performance is still an open problem ~\cite{IlarioCorrer_2025,mordacci2025}.

To address this challenge, QAS leverages a variety of classical optimization and search strategies, including evolutionary algorithms~\cite{rattew2020domainagnosticnoiseresistanthardwareefficientevolutionary,PhysRevApplied.16.044039}, reinforcement learning~\cite{patel2024curriculumreinforcementlearningquantum,ostaszewski2021reinforcement}, differentiable algorithms~\cite{Zhang_2022}, and Bayesian optimization~\cite{duong2022quantumneuralarchitecturesearch}. These methods aim to automatically discover circuit architectures that optimize a target objective.

Several works have explored the application of QAS techniques to QSP. In~\cite{kuo2021quantumarchitecturesearchdeep} and~\cite{Zhu2023QuantumAS}, reinforcement learning approaches were employed to automatically design circuits for the preparation of Bell and GHZ states. Kolle et al.~\cite{kolle2024reinforcement} introduced a reinforcement learning algorithm for the synthesis of circuits with the Clifford+T gate set. Furthermore, Altmann et al.~\cite{10821312} conducted a comparative analysis of multiple reinforcement learning strategies and a genetic algorithm for GHZ-state preparation. Another noteworthy contribution is~\cite{Creevey2023GASP}, where the authors investigated the use of genetic algorithms for the preparation of gaussian states and $W$ states up to 10 qubits. 

More recently, in 2025, Bartra et al.~\cite{11250254} introduced diffusion models for quantum circuit generation, applying them both to GHZ-state preparation and a quantum classification task. Moreover, different QAS algorithms were tested to produce the encoding circuit for various quantum machine learning tasks in~\cite{rapp2025reinforcement}. Generative approaches were also explored for circuit synthesis and state preparation with limited circuit depth~\cite{kolle2025evaluating}.

In 2026, Stenzel et al.~\cite{stenzel2026reinforcement} investigated two reinforcement learning frameworks: one in which an agent selects both gates and rotation angles, and another where the agent selects only the gates, while the rotation angles are determined through classical optimization. These frameworks were evaluated on computational basis states and Bell states. Finally, Mordacci et al.~\cite{mordacci2026approximate} tested a reinforcement learning algorithm for the preparation of both fixed and random states of up to 4 qubits.

This paper provides the following new contributions: 1) a novel approximate QSP algorithm based on curriculum learning and proximal policy optimization is provided; 2) the performance of the framework is assessed on both predefined and random states; 3) the algorithm is tested in both ideal and noisy simulation.

The remainder of the paper is organized as follows. In Section~\ref{rl}, a brief introduction to the fundamentals of reinforcement learning and the main components of the architecture is provided, namely the proximal policy optimization and the Actor-Critic paradigm . In Section~\ref{arch}, the proposed architecture is presented. In Section~\ref{res}, the results achieved on W, Dicke$_2$, and random states are presented for both the ideal and the noisy scenarios. Finally, Section~\ref{concl} concludes the paper with a summary of the main results and a discussion of future work.

\section{Reinforcement Learning}\label{rl}
Reinforcement Learning (RL)~\cite{sutton1998reinforcement} is a machine learning paradigm in which an agent learns to make decisions by interacting with an environment. During these interactions, the agent operates over a sequence of discrete time steps. At each step $t$, the environment provides the agent with a state or observation $s_t$. Based on this information, the agent selects an action $a_t$ from an action space $A$ according to a policy $\pi(a_t| s_t)$ and receives a reward $r_t$ together with the next state $s_{t+1}$. The policy $\pi$ defines how actions are chosen given the states, which means that for a given state $s_t$, it outputs a probability distribution over the possible actions. Once the action $a_t$ is executed, the environment responds by providing the next state $s_{t+1}$ with a scalar value $r_t$, which evaluates the quality of the selected action. The process continues until the agent reaches a terminal state or a predefined stopping criterion, such as a maximum number of steps. An episode is defined as the agent starting from an initial state and following this process all the way through to the terminal state or to a stopping criterion.

The discounted return $R_t = \sum_{t'=t}^T \gamma^{t'-t}r_{t'}$ is the running sum of future rewards from step $t$ onward, in which each reward further ahead is discounted by a factor $\gamma\in(0,1]$. The discount rate $\gamma$ is selected to control how future rewards are weighted. When $\gamma$ is close to $1$, the agent becomes far-sighted, heavily valuing long term rewards and planning multiple steps ahead to maximize its total future reward. If gamma is decreased, the agent becomes short-sighted, focusing strictly on immediate reward while ignoring the long term consequences of its choices. The goal of the agent is to maximize the expected return from each state $s_t$ in the training process.

Two broad families of methods address the resulting optimization problem: value-based methods, which estimate the expected cumulative reward of states or state-action pairs, and policy-based methods, which directly optimize the parameters of $\pi$ to maximize the expected return.

The state-value function describes the expected return obtained by an agent when starting from a state $s$ and following a policy $\pi$:
\begin{equation}
    V^\pi(s)=\mathbb{E}[R_t\mid s_t=s].
\end{equation}

The action-value function, or Q-value, gives a more specific measure. It represents the expected return obtained by taking action $a$ in state $s$ and the following policy $\pi$:
\begin{equation}
    Q^\pi(s,a)=\mathbb{E}[R_t\mid s_t=s,a_t=a].
\end{equation}

The optimal action-value function is defined as
\begin{equation}
    Q^*(s, a) = \max_\pi Q^\pi(s, a),
\end{equation}
and represents the highest expected return that can be obtained by taking action $a$ in state $s$ and then following the best possible policy.  Value-based methods learn value functions, such as $V^\pi$ or $Q^\pi$, and use them to guide the action of the agent.

Another useful quantity is the advantage function, defined as:
\begin{equation}
    A^\pi(s, a) = Q^\pi(s, a)-V^\pi(s).
\end{equation}
it measures how much better or worse an action $a$ is compared with the expected performance of the policy in state $s$. A positive advantage means that the action is expected to perform better than the policy's average behavior in that state, while a negative advantage means that it is expected to perform worse.

In contrast, policy-based methods directly learn the policy that determines which actions the agent should take. Instead of first estimating a value function and then deriving a policy from it, these methods parameterize the policy as a function of the state of the agent $\pi_\theta(a\mid s)$, where $\theta$ denotes the parameters of the policy. For a stochastic policy, it represents the probability of selecting action $a$ given state $s$. The objective is to find the policy parameters that maximize the expected return:
\begin{equation}
    J(\theta)=\mathbb{E}_{\pi_\theta}[R_t].
\end{equation}
The parameters $\theta$ are updated directly in the direction that improves the performance of the policy. A common approach is policy gradient, where the gradient of the expected return with respect to the policy parameters is estimated and used to update the policy. One example of policy gradient algorithm is REINFORCE~\cite{williams1992simple}. The standard REINFORCE algorithm suffers from high variance gradient estimates, making the training very hard. Different architectures have been implemented to address this problem, such as the Actor-Critic architecture.

\subsection{Actor-Critic Architecture}
Actor-Critic~\cite{konda1999actor} methods represent a hybrid architecture that combines the advantages of both policy-based and value-based reinforcement learning. This framework consists of two separate components: the Actor, which is responsible for selecting actions by learning a policy $\pi(a_t, s_t)$, and the Critic, which evaluates the quality of those actions by estimating a value function $V^\pi(s)$ or expected future rewards. During training, the critic provides feedback to the actor. This feedback is then used to update both components: the critic is updated to be more precise in its feedback, while the actor updates its policy parameters in a direction that favors actions with positive feedback. By utilizing a critic to reduce the variance of the policy gradient, these methods often achieve more stable and efficient learning compared to pure policy gradient approaches. 

\subsection{Proximal Policy Optimization}
Naively applying large gradient steps to $\pi_\theta$ can cause destructively large changes in policy behavior, since even a small parameter update can induce an arbitrarily large change in the resulting action distribution. Trust-region methods constrain the size of each policy update to prevent this instability. 
Proximal Policy Optimization (PPO)~\cite{schulman2017proximal} achieves a similar effect to trust-region approaches. 

PPO defines the probability ratio between the new and old policy for a given state-action pair,
\begin{equation}
    r_t(\theta)=
    \frac{\pi_\theta(a_t|s_t)}
    {\pi_{\theta_{\mathrm{old}}}(a_t|s_t)}
\end{equation}
and optimizes a clipped surrogate objective that discourages the ratio from moving too far from 1:
\begin{equation}
L^{\mathrm{CLIP}}(\theta) =
\mathbb{E}_t \left[
\min \left(
r_t(\theta)\hat{A}_t,\;
\mathrm{clip}\left(r_t(\theta), 1-\epsilon, 1+\epsilon\right)\hat{A}_t
\right)
\right]
\end{equation}
where $r_t(\theta)$ measures how much the probability of taking a given action changes after the update, $\hat{A}_t$ is the estimated advantage of action $a_t$, indicating how good an action is, and $\epsilon$ is a hyperparameter that controls the maximum variation of the policy. When the advantage is positive, the objective caps the incentive to increase the action probability beyond $1+\epsilon$ times its old value; when negative, it caps the incentive to decrease it below $1-\epsilon$. This removes the incentive for the optimizer to make excessively large updates, leading to more robust and stable learning performance.

The full PPO loss combines 3 terms: the clipped policy objective, a value-function regression loss $L^{VF}(\phi)=(V_\phi(s_t)-\hat{R}_t)^2$, and an entropy bonus $\mathcal{H}[\pi_\theta(\cdot\mid s_t)]$ that regularizes against premature convergence to a deterministic policy:
\begin{equation}
    L(\theta,\phi)=\mathbb{E}_t\big[L^{CLIP}(\theta)-c_1L^{VF}(\phi) + c_2\mathcal{H}[\pi_\theta(\cdot\mid s_t)]\big]
\end{equation}
with $c_1$ and $c_2$ weighting the value and entropy terms, respectively. A too small entropy coefficient $c_2$ allows the policy to collapse onto a narrow set of behaviors before adequately exploring the action space, while a too large value prevents convergence to the optimal policy.

The training proceeds by alternating two phases: a data-collection phase, in which the current policy is rolled out in the environment for a fixed number of steps per environment to collect a batch of transitions, and an optimization phase.

\subsection{Curriculum Learning}
Curriculum Learning (CL)~\cite{bengio2009curriculum} is a training strategy inspired by humans and animals learn, in which training examples are presented according to a progression of increasing difficulty rather than in a random order. Instead of exposing the model directly to the full complexity of the target problem, training starts from simpler instances and gradually moves towards harder ones. This allows the model to use the knowledge acquired on easy tasks on more complex ones.

In RL~\cite{narvekar2020curriculum}, a curriculum consists of a sequence of tasks through which the agent is trained before reaching the target task. This is beneficial when rewards are sparse. When training starts directly from the most challenging configuration, the agent may rarely or never reach a terminal state associated with a positive reward, so the advantage estimates $\hat{A}_t$ provides little useful feedback and the policy struggles to improve. By initially training on simpler tasks, where successful episodes are more frequent, the agent can learn information and find a meaningful policy initialization. This knowledge can then be transferred to more complex stages, facilitating the learning of the target task.

\section{Proposed Architecture}\label{arch}
This section presents the proposed framework based on CL and a PPO agent implemented within an Actor-Critic architecture for autonomous quantum circuit design, in which an RL agent learns to construct, gate by gate, a parameterized quantum circuit that prepares a target quantum state. Rather than fixing a gate topology and optimizing only continuous parameters, the framework treats the choice of gate type, target qubit(s), and gate ordering as a discrete sequential decision problem solved with RL, while continuous rotation angles are handled by a nested classical optimization routine.

\subsection{Action Space}
The environment defines a discrete action space consisting of every legal single-qubit rotation and every legal two-qubit entangling operation available on the register. Concretely, for an $n$-qubit register, the action set comprises:
\begin{itemize}
    \item $3n$ single-qubit rotation actions, one for each rotation ($R_x$, $R_y$, $R_z$) applied to each of the $n$ qubits;
    \item $n(n-1)$ CNOT actions, one for each ordered pair of distinct (control, target) qubits.
\end{itemize}

Therefore, each discrete action selects a gate \emph{type} and \emph{wire placement}, and no continuous parameter is chosen by the policy at this stage.

\subsection{Observation Space}
The observation supplied to the policy is built from the state achieved by the quantum circuit, the number of gates used so far, and the residual vector between the current and the target amplitudes.

\subsection{Episode Dynamics}
An episode begins from the all-zero state $\ket{0}^{\otimes n}$ and proceeds by repeated action selection: at each step $t$, the agent appends the selected gate to the current circuit. Since rotation gates require a parameter value that the discrete action space does not specify, a new rotation parameter is initialized from a small random perturbation around zero in order not to deviate too much from the best solution found at step $t-1$. The entire set of accumulated rotation parameters is then optimized by a classical inner loop before the environment reports its next observation. The optimization minimizes the infidelity between the generated and the target state:
\begin{equation}
    L = 1 - F(\psi, \phi)
\end{equation}
where $F(\psi, \phi) = |\braket{\psi|\phi}|^2$ has $\psi$ as the target state and $\phi$ as the current state. Early stopping is implemented to interrupt optimization when the improvement becomes negligible, thereby reducing computational overhead.

The episode terminates successfully once the optimized distance falls below a target threshold and is truncated if a maximum number of gates is reached. 

\subsection{Reward Function}
At each step $t$, the agent appends a gate to the circuit and receives a reward based on how much the new gate decreases the infidelity between the approximated state and the target state. The reward is defined as
\begin{equation}
    r_t = \lambda\left[-\log(D_t+\epsilon) + \log(D_{t-1}+\epsilon)\right] - p,
    \label{eq:reward}
\end{equation}
where $D_t$ is the current distance between the approximated state after step $t$ and the target state, $D_{t-1}$ is the previously achieved distance, $\lambda>0$ is a scaling factor, $\epsilon>0$ is a small constant set to $10^{-16}$, and $p>0$ is a penalty factor used to discourage the generation of unnecessary deep circuits.

Two additional components are added to the function. The first is a \emph{milestone reward}, which provides a discrete bonus the first time, within an episode, that the distance crosses a predefined order of magnitude threshold, such as $10^{-1}$ or $10^{-2}$. These intermediate rewards provide additional learning signals when the agent makes significant progress towards the target, even if the target distance has not yet been reached.

The second component provides a terminal bonus awarded when the target distance threshold is satisfied. Specifically, the new bonus is defined as
\begin{equation}
    r_b = \beta \exp\left(-0.5 \cdot \max\left( g-g^\star, -2\right)\right),
\end{equation}
where $g$ is the number of gates in the current solution, $g^\star$ is the minimum gate count among the best solutions found so far during the training, and $\beta$ controls the magnitude of the bonus. This formulation encourages the discovery of circuits that improve upon the current best solution while assigning different rewards to solutions with different gate counts. The lower bound imposed by the maximum function limits the bonus for solutions that substantially outperform the current best, while the exponential term progressively penalizes solutions with more gates. Consequently, the agent receives a more informative signal for distinguishing between valid solutions of different circuit complexities.

\subsection{Network Implementation}
The actor and the critic are implemented as two multilayer perceptrons of matching architecture.
Both actor and critic are implemented using neural networks that consist of three fully connected layers: $Input \rightarrow 256 \rightarrow 256 \rightarrow 256 \rightarrow output$. The actor network has a final softmax layer that produces the action probability distribution, while the critic network outputs a scalar state-value estimate.

\subsection{Action Masking}
Standard PPO assumes that the action space available to the agent is fixed and that all actions are valid in every state. However, structured combinatorial problems, such as quantum circuit construction, often violate this assumption because the validity or usefulness of an action depends on the current state of the circuit. Two common approaches can be adopted to handle invalid actions: penalizing them through the reward signal after they have been selected, or excluding them from the action distribution before sampling. The latter approach, known as \emph{action masking}~\cite{huang2020closer}, is generally preferred when invalid actions can be identified explicitly, as it prevents the agents from wasting exploration steps on actions that cannot contribute to a valid solution.

In the proposed implementation, the environment provides a boolean mask $m\in{0,1}^{|A|}$ at each time step, indicating the validity of each action in the discrete action space ($A$). The mask is applied to the logits produced by the action network before the action probabilities are computed. Specifically, the logits associated with invalid actions are set to $-\infty$ before applying the softmax function. Consequently, masked actions receive zero probability, and the policy distribution is restricted to the set of valid actions.

Two masking rules are implemented:
\begin{itemize}
    \item \textbf{CNOT operations with inactive control qubits}. A CNOT action is masked if its control qubit is still in the initial state $\ket{0}$, which means that no rotation has yet been applied to the qubit. In this case, a CNOT acts as the identity on the current state and cannot contribute to the preparation of the target state.
    \item \textbf{Redundant gate operations}. An action is masked if it would exactly undo a previously applied gate. This rule excludes rotations identical to preceding rotations, with the same axis and target qubits, as well as CNOT operations with the same control-target pair.
\end{itemize}

These constraints reduce the effective action space at each step, limiting redundant operations and allowing the agent to focus its exploration on potentially useful circuit configurations.

\subsection{Curriculum Learning for State Preparation}
For target states involving more than 4 qubits, training from scratch becomes slow, as seen in~\cite{mordacci2026approximate}. As the number of qubits increases, the circuit search space grows, and a randomly initialized policy rarely discovers an effective sequence of gates within a practical training budget. 
To address this limitation, this new framework adopts a curriculum learning strategy that decomposes the original problem into a sequence of state preparation tasks of increasing size. Each stage builds upon the solution obtained in the preceding stage, transferring both the best available circuit and the compatible policy network weights to the next problem.

Two strategies are employed to construct the curriculum, depending on the structure of the target state.

For predefined states with a similar structure across different numbers of qubits, such as Dicke and W states, the target at each stage is generated by evaluating the same state definition for the corresponding smaller system.
For instance, considering the preparation of the $W_n$ state, the PPO agent initially learns how to prepare the three-qubit $W_3$ state starting from the initial state $\ket{0}^{\otimes 3}$. Once the corresponding circuit has been discovered, this circuit is reused as the starting point for the next stage. To prepare $W_4$, an additional qubit initialized in $\ket{0}$ is appended to the existing three-qubit state, yielding $\ket{W_3}\otimes\ket{0}$. The agent then searches for the additional gates required to transform this intermediate state into $W_4$. The same procedure is then iteratively repeated as the number of qubits increases. More generally, once a circuit preparing $W_{n-1}$ has been obtained, the corresponding state is extended with an additional qubit initialized in $\ket{0}$, yielding $\ket{W_{n-1}}\otimes\ket{0}$, and the agent learns the operations needed to transform it into $W_n$. 

For generic random states, a different strategy is adopted. The framework uses the Schmidt decomposition to derive a sequence of smaller sub-targets. Given a random $n$-qubit state $\ket{\psi_n}$, its Schmidt decomposition is computed across the bipartition separating the last qubit from the remaining $n-1$ qubits. The dominant Schmidt component is then used to define the $n-1$-qubit sub-target. This component provides the best rank-one approximation across the chosen bipartition, with the corresponding $n-1$-qubit Schmidt vector defining the target for the preceding stage. The decomposition is applied recursively to construct the curriculum down to the smallest system size considered (2 qubits).

At each subsequent curriculum stage, the agent does not restart circuit construction from $\ket{0}^{\otimes n}$. Instead, the circuit obtained in the previous stage is retained, including its optimized gate parameters, and extended to the larger register. The newly introduced qubit is initialized in $\ket{0}$, allowing the agent to focus its exploration on the additional operations required to incorporate the new qubit and approach the new target state. This circuit warm-start strategy exploits the structure of the previously discovered solution and reduces the need to relearn operations that are already effective.

In addition to reusing the circuit, the framework transfers the weights of the policy network between consecutive curriculum stages rather than initializing from scratch. Since the hidden layer width is fixed by the network architecture and does not depend on the number of qubits, the weights and biases of compatible intermediate layers can be transferred without modifications. In contrast, the input layer depends on the dimensionality of the observation space, which varies with the number of qubits, while the policy output depends on the size of the action space. Consequently, these layers may have different dimensions across stages and require a new initialization. By preserving the compatible network parameters, the framework allows the policy to retain useful representations learned during earlier stages rather than starting each new task with an entirely untrained network.

\section{Results}\label{res}
The proposed architecture is implemented using the PennyLane library~\cite{bergholm2018pennylane} for the construction of the circuit and StableBaseline3~\cite{raffin2021stable} for the network implementation. The tests are performed using the simulator provided by PennyLane, executed on a Linux machine equipped with an AMD EPYC 7282 CPU and 256 GB of RAM, supplied by the HPC facility of the University of Parma. Moreover, the tests are executed using 16 parallel environments for states with more than two qubits, while only a single environment is employed for the two-qubit experiments. The agent is updated every $128$ steps.

The penalty factor $p$ is set to $1$, and the multiplier $\lambda$ is set to $10$. The infidelity threshold that the agent must reach in order to receive the final reward is set to $10^{-2}$, and the $\beta$ factor in the final reward is set to $75$. The action space is composed of the three possible single-qubit rotations ($R_x$, $R_y$, and $R_z$) and the CNOT gate as the entangling gate. Furthermore, whenever a new gate is appended to the circuit, a short training is performed to determine the optimal $\theta$ parameters of the circuit. 

The Adam optimizer is used to train both the agent and the internal quantum circuit, with learning rates $10^{-4}$ and $0.05$, respectively.

Three types of quantum states have been considered: the W state, defined as
\begin{equation}
    \ket{W_n} = \frac{1}{\sqrt{n}} \sum_{k=1}^{n} \ket{0}^{\otimes (k-1)} \otimes \ket{1} \otimes \ket{0}^{\otimes (n-k)}
\end{equation}

the Dicke$_2$ state, corresponding to the equal superposition of all computational basis states containing exactly 2 excitations,
\begin{equation}
    \ket{D_n^{(2)}} = \binom{n}{2}^{-1/2} \sum_{\substack{x \in \{0,1\}^n \\ |x| = 2}} \ket{x}
\end{equation}
and randomly generated quantum states.

Tables~\ref{tab:results_w}, ~\ref{tab:results_dicke}, and~\ref{tab:results_random} report for W, Dicke$_2$, and random states, respectively, the maximum number of gates per episode and the training time required for each configuration. Since the agent prepares the $n$-qubit state starting from the ($n-1$)-qubit state, the reported time corresponds to the time required to prepare the $n$-qubit state from the previously prepared ($n-1$)-qubit state. The training is stopped when the agent reaches a success rate of $98\%$ and does not find a better solution from at least $10000$ steps. In any case, a maximum training limit of 3 days is imposed.

The results reveal differences in the computational cost of the different target states. For W states, all stages up to 10 qubits are completed within approximately 9 hours, with the maximum number of gates set to 70. Training time increases considerably for larger systems, reaching approximately 48 hours at 11 and 12 qubits, while the 3-day limit is reached with 13 qubits. Dicke$_2$ states present a greater computational cost: the time limit is reached from 8 qubits, and the maximum number of gates must be increased to 200 for 10 qubits. Finally, random states are the most demanding targets, with training time increasing from approximately 26 minutes for 2 qubits to 48 hours with 5 qubits. The 3-day limit is reached for all subsequent stages, while the maximum number of gates increases from 20 to 350.
For all stages that reach the 3-day limit, the reported results correspond to the best circuits discovered within the time limit; consequently, additional training could potentially yield further improvements.

\begin{table}[htbp]
    \centering

    \begin{tabular}{|c|c|c|}
        \hline
        \textbf{n} & \textbf{Max \#gates} & \textbf{Training time} \\
        \hline
        3 & 20 & <2h \\
        \hline
        4 & 30 & $\sim$2h \\
        \hline
        5 & 40 & $\sim$2h \\
        \hline
        6 & 50 & $\sim$4h \\
        \hline
        7 & 70 & $\sim$4h \\
        \hline
        8 & 70 & $\sim$5h \\
        \hline
        9 & 70 & $\sim$6h \\
        \hline
        10 & 70 & $\sim$9h \\
        \hline
        11 & 70 & $\sim$48h \\
        \hline
        12 & 80 & $\sim$48h \\
        \hline
        13 & 90 & 72h$^\dagger$ \\
        \hline
    \end{tabular}
    \caption{Maximum number of gates per episode and training time for the preparation of $n$-qubit W states. The training time refers to preparing the $n$-qubit state from the previously prepared $(n-1)$-qubit state ($^\dagger$: 3-day limit reached)}
    \label{tab:results_w}
\end{table}

\begin{table}[htbp]
    \centering
    \begin{tabular}{|c|c|c|}
        \hline
        \textbf{n} & \textbf{Max \#gates} & \textbf{Training time} \\
        \hline
        4 & 30 & $\sim$9h \\
        \hline
        5 & 40 & $\sim$10h \\
        \hline
        6 & 70 & $\sim$24h \\
        \hline
        7 & 80 & $\sim$48h \\
        \hline
        8 & 140 & 72h$\dagger$ \\
        \hline
        9 & 150 & 72h$\dagger$ \\
        \hline
        10 & 200 & 72h$\dagger$ \\
        \hline
    \end{tabular}
    \caption{Maximum number of gates per episode and training time for the preparation of $n$-qubit Dicke$_2$ states. The training time refers to preparing the $n$-qubit state from the previously prepared $(n-1)$-qubit state ($^\dagger$: 3-day limit reached)}
    \label{tab:results_dicke}
\end{table}

\begin{table}[htbp]
    \centering
    \begin{tabular}{|c|c|c|}
        \hline
        \textbf{n} & \textbf{Max \#gates} & \textbf{Training time} \\
        \hline
        2 & 20 & $\sim$26m \\
        \hline
        3 & 40 & $\sim$2h \\
        \hline
        4 & 60 & $\sim$12h \\
        \hline
        5 & 80 & $\sim$48h \\
        \hline
        6 & 150 & 72h$\dagger$ \\
        \hline
        7 & 350 & 72h$\dagger$ \\
        \hline
    \end{tabular}
     \caption{Maximum number of gates per episode and training time for the preparation of $n$-qubit random states. The training time refers to preparing the $n$-qubit state from the previously prepared $(n-1)$-qubit state ($^\dagger$: 3-day limit reached)}
    \label{tab:results_random}
\end{table}

All results presented are obtained by expressing the gate sets of all reference algorithms in terms of the gate set adopted by the proposed agent: $R_x$, $R_y$, $R_z$, and CNOT. The mean results are computed over 10 independent runs, while the minimum results correspond to the best circuit discovered across these runs. All circuits are evaluated using Qiskit, with the transpiler optimization level set to 0 to prevent additional compiler optimizations from altering the circuit structure and gate count, thereby ensuring a consistent basis for comparing the resources required by the different methods.

\pgfplotsset{
  wstate plot/.style={
    width=0.5\linewidth,
    height=0.4\linewidth,
    xlabel={Number of Qubits},
    xmin=2.5, xmax=13.5,
    xtick={3,4,...,13},
    ymin=0,
    grid=major,
    grid style={dashed, gray!30},
    tick label style={font=\small},
    label style={font=\small},
    legend style={font=\small, at={(0.02,0.98)}, anchor=north west,
                  draw=gray!60, rounded corners=2pt},
    legend cell align=left,
  },
  st min/.style ={color=blue,           mark=square*,   thick},
  st mean/.style={color=red,            mark=*,         thick, dashed,
                  mark options={solid}},
  st svd/.style ={color=green!60!black, mark=triangle*, thick},
  st cruzopt/.style={color=orange,         mark=pentagon*, thick, dashed},
  st iten/.style={color=violet,         mark=pentagon*, thick},
}

\begin{figure}[htbp]
\centering
\begin{tikzpicture}
\begin{axis}[wstate plot, ylabel={Gates}]
\addplot[st min] coordinates {
    (3,7) (4,11) (5,15) (6,19) (7,23) (8,27)
    (9,31) (10,35) (11,39) (12,43) (13,48)
};
\addplot[st mean] coordinates {
    (3,7) (4,11) (5,15.5) (6,19.3) (7,24.2) (8,28.1)
    (9,32.9) (10,36.6) (11,40.9) (12,44.67) (13,50.67)
};
\addplot[st svd] coordinates {
    (3,11) (4,16) (5,21) (6,26) (7,31) (8,36)
    (9,41) (10,46) (11,51) (12,56) (13,61)
};
\addplot[st cruzopt] coordinates {
    (3,7) (4,11) (5,15) (6,19) (7,23) (8,27)
    (9,31) (10,35) (11,39) (12,43) (13,47)
};
\addplot[st iten] coordinates {
    (3,9) (4,19.1) (5,35.3) (6,55) (7,88) (8,148)
    (9,259) (10,347)
};

\legend{Min, Mean, Exact~\cite{cruz2019efficient}, Cruz Opt, Gen~\cite{Creevey2023GASP}}
\end{axis}
\end{tikzpicture}
\caption{Total gate count for preparing the $W$ state: minimum and mean over 10 runs of the proposed method, compared with the exact construction of Cruz et al.~\cite{cruz2019efficient}, its optimized version, and the generative approach of Creevey et al.~\cite{Creevey2023GASP}.}
\label{fig:w_state_gates}
\end{figure}
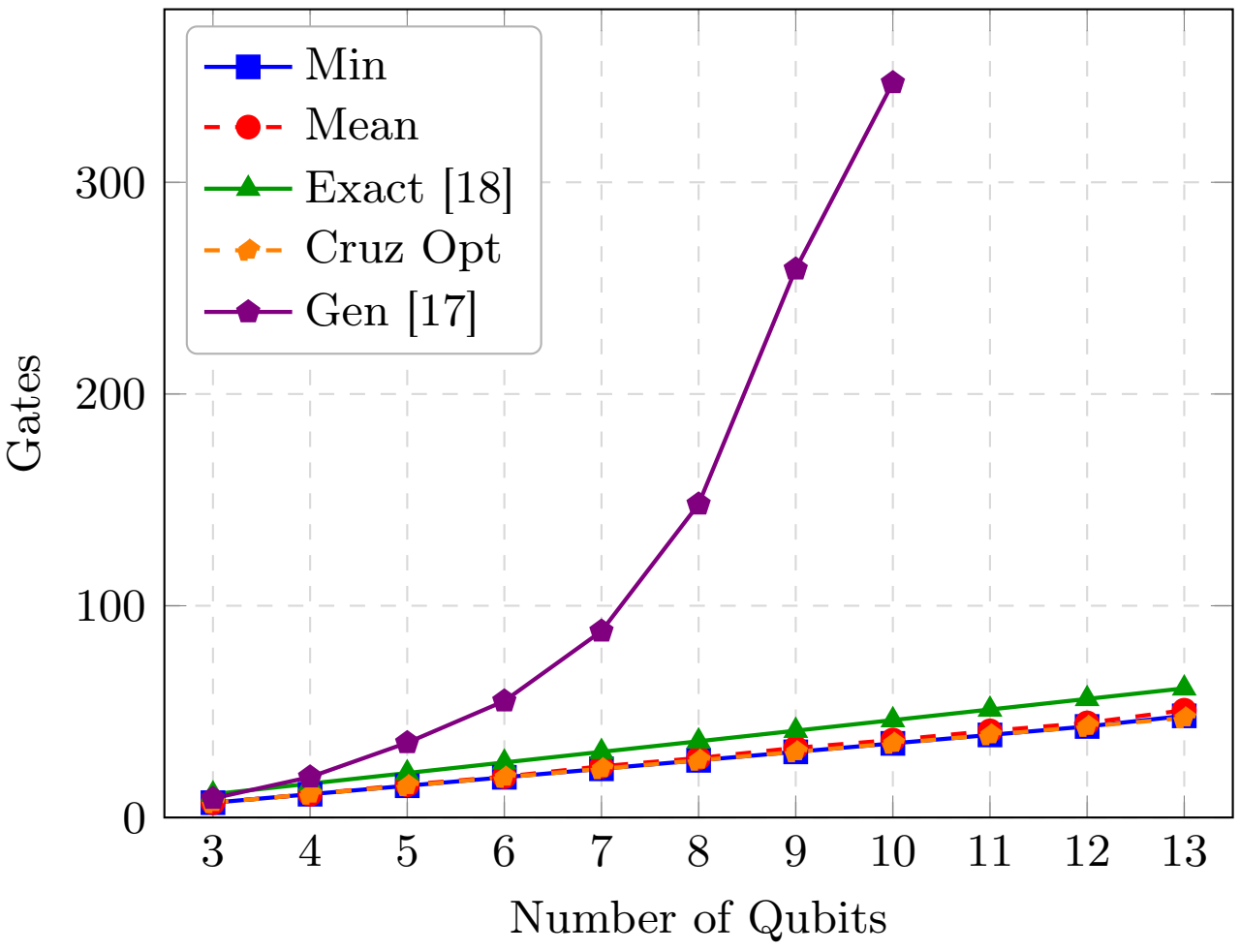

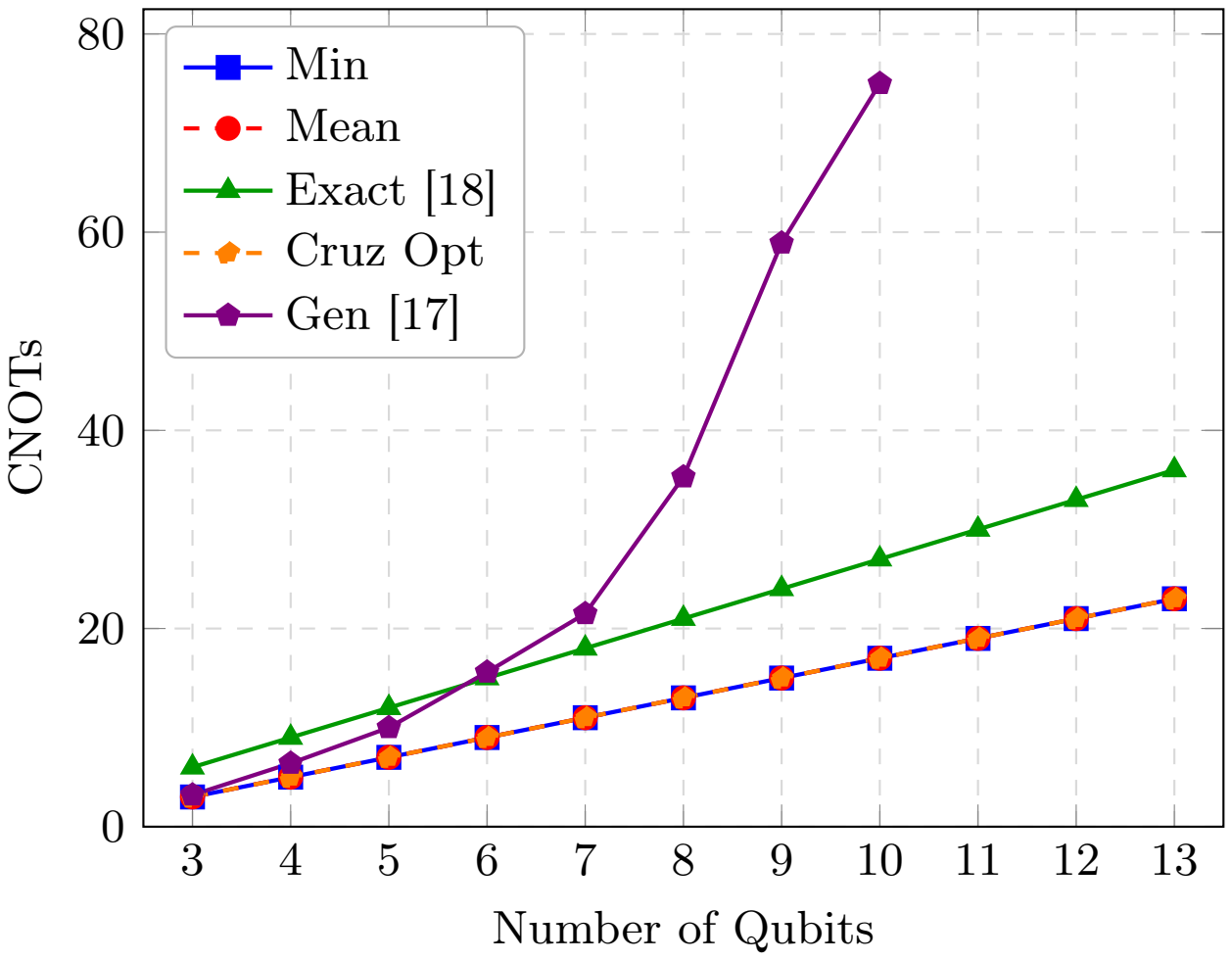
\begin{figure}[htbp]
\centering
\begin{tikzpicture}
\begin{axis}[wstate plot, ylabel={CNOTs}]
\addplot[st min] coordinates {
    (3,3) (4,5) (5,7) (6,9) (7,11) (8,13)
    (9,15) (10,17) (11,19) (12,21) (13,23)
};
\addplot[st mean] coordinates {
    (3,3) (4,5) (5,7) (6,9) (7,11) (8,13)
    (9,15) (10,17) (11,19) (12,21) (13,23)
};
\addplot[st svd] coordinates {
    (3,6) (4,9) (5,12) (6,15) (7,18) (8,21)
    (9,24) (10,27) (11,30) (12,33) (13,36)
};
\addplot[st cruzopt] coordinates {
    (3,3) (4,5) (5,7) (6,9) (7,11) (8,13)
    (9,15) (10,17) (11,19) (12,21) (13,23)
};
\addplot[st iten] coordinates {
    (3,3.2) (4,6.4) (5,10) (6,15.6) (7,21.5) (8,35.3)
    (9,58.9) (10,75)
};
\legend{Min, Mean, Exact~\cite{cruz2019efficient}, Cruz Opt, Gen~\cite{Creevey2023GASP}}
\end{axis}
\end{tikzpicture}
\caption{CNOT count for preparing the $W$ state, compared with the exact construction of Cruz et al.~\cite{cruz2019efficient}, its optimized version, and the generative approach of Creevey et al.~\cite{Creevey2023GASP}.}
\label{fig:w_state_cnots}
\end{figure}

\begin{figure}[htbp]
\centering
\begin{tikzpicture}
\begin{axis}[wstate plot, ylabel={Depth}]
\addplot[st min] coordinates {
    (3,5) (4,5) (5,8) (6,10) (7,11) (8,11)
    (9,11) (10,12) (11,14) (12,14) (13,14)
};
\addplot[st mean] coordinates {
    (3,5.2) (4,7.2) (5,8.1) (6,10.7) (7,11.6) (8,12.8)
    (9,11) (10,12) (11,14) (12,14) (13,14)
};
\addplot[st svd] coordinates {
    (3,9) (4,9) (5,13) (6,13) (7,13) (8,13)
    (9,17) (10,17) (11,17) (12,17) (13,17)
};
\addplot[st cruzopt] coordinates {
    (3,5) (4,6) (5,8) (6,9) (7,9) (8,9)
    (9,11) (10,12) (11,12) (12,12) (13,12)
};
\legend{Min, Mean, Exact~\cite{cruz2019efficient}, Cruz Opt}
\end{axis}
\end{tikzpicture}
\caption{Circuit depth for preparing the $W$ state, compared with the exact construction of Cruz et al.~\cite{cruz2019efficient}, and its optimized version.}
\label{fig:w_state_depth}
\end{figure}
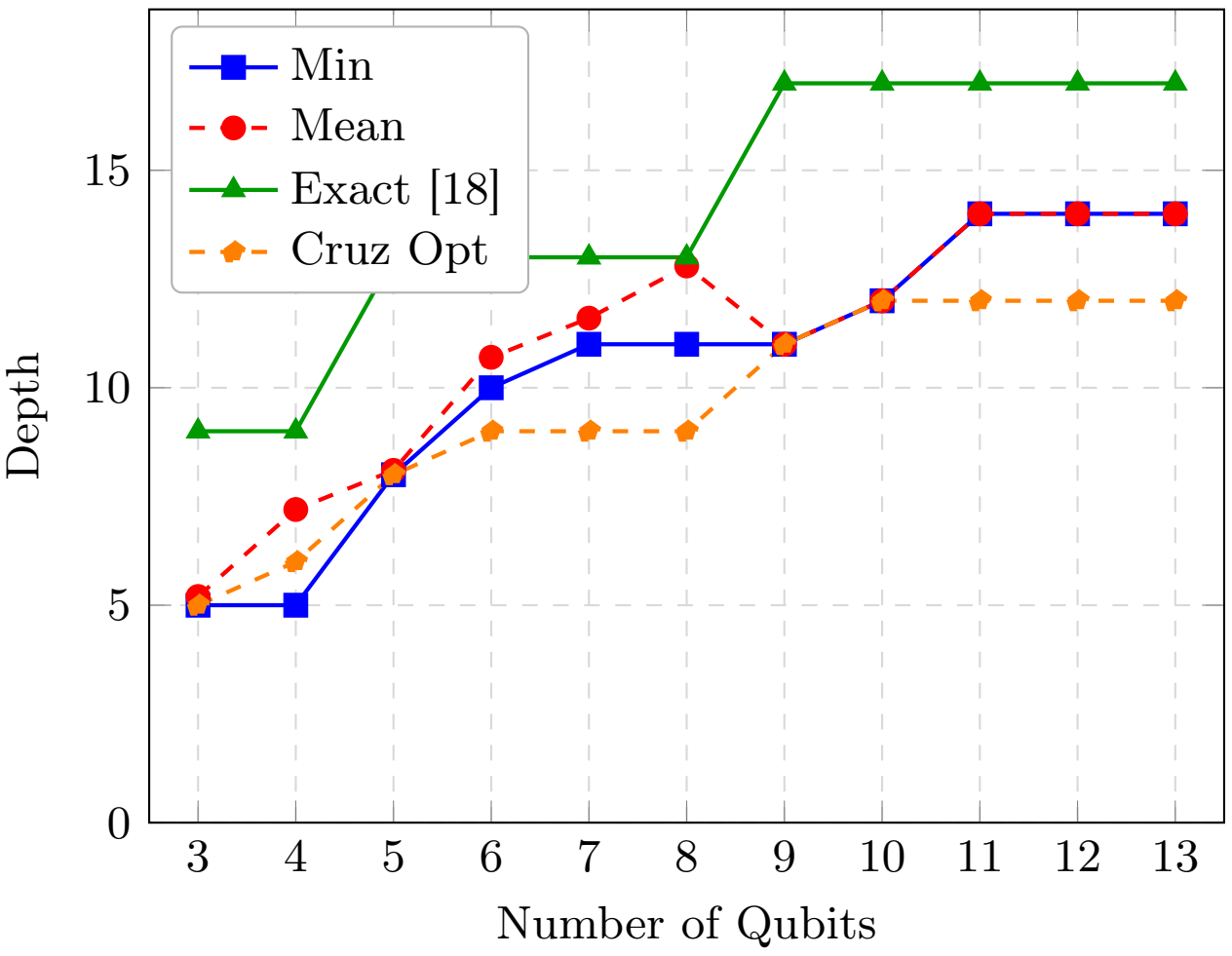

Figures~\ref{fig:w_state_gates},~\ref{fig:w_state_cnots}, and~\ref{fig:w_state_depth} compare the circuits discovered for W states in terms of total gate count, number of CNOT gates, and circuit depth, respectively. The best circuits found by the agent exhibit linear growth in gate count, following $4n-5$ for $n\leq12$ and reaching 48 gates at $n=13$. This compares favorably with the exact construction proposed by Cruz et al.~\cite{cruz2019efficient}, which requires $5n-4$ gates. The mean gate count remains within approximately 3 gates of the best result across the entire range, indicating that the agent consistently discovers solutions close to the best circuits found during training. The difference is even more pronounced when compared with the genetic algorithm approach implemented in~\cite{Creevey2023GASP}, which requires 347 gates for 10 qubits, whereas the proposed method requires only 35.

The reduction is particularly significant in terms of CNOT count. All training runs converge to circuits containing exactly $2n-3$ CNOT gates, compared with $3(n-1)$ in the exact construction. This corresponds to a reduction of approximately one third; for $n=13$, the proposed method requires 23 CNOTs, compared with 36 in the reference construction. The discovered circuits also exhibit lower depth than the exact construction for every considered system size, reaching a depth of 14 with 13 qubits, compared with 17 for the Cruz algorithm. 

However, when the optimized version of the Cruz construction is considered, the solutions achieved by the agent have the same number of gates and CNOTs. Instead, the depth is slightly higher since the reward function does not consider the depth.

\begin{figure}[htbp]
\centering
\begin{tikzpicture}
\begin{axis}[wstate plot, xmin=3.5, xmax=10.5, xtick={4,5,...,10},
    ylabel={Gates}]
\addplot[st min] coordinates {
    (4,9) (5,23) (6,33) (7,52) (8,72)
    (9,86) (10,107)
};
\addplot[st mean] coordinates {
    (4,10.5) (5,25.4) (6,38.9) (7,71.7) (8,93.5)
    (9,120.8) (10,146)
};
\addplot[st svd] coordinates {
    (4,21) (5,37) (6,53) (7,84) (8,115)
    (9,131) (10,147)
};
\legend{Min, Mean, Exact~\cite{bartschi2022short}}
\end{axis}
\end{tikzpicture}
\caption{Total gate count for preparing the Dicke$_2$ state: minimum and mean over 10 runs of the proposed method, compared with the exact construction of B\"artschi et al.~\cite{bartschi2022short}.}
\label{fig:dicke_state_gates}
\end{figure}
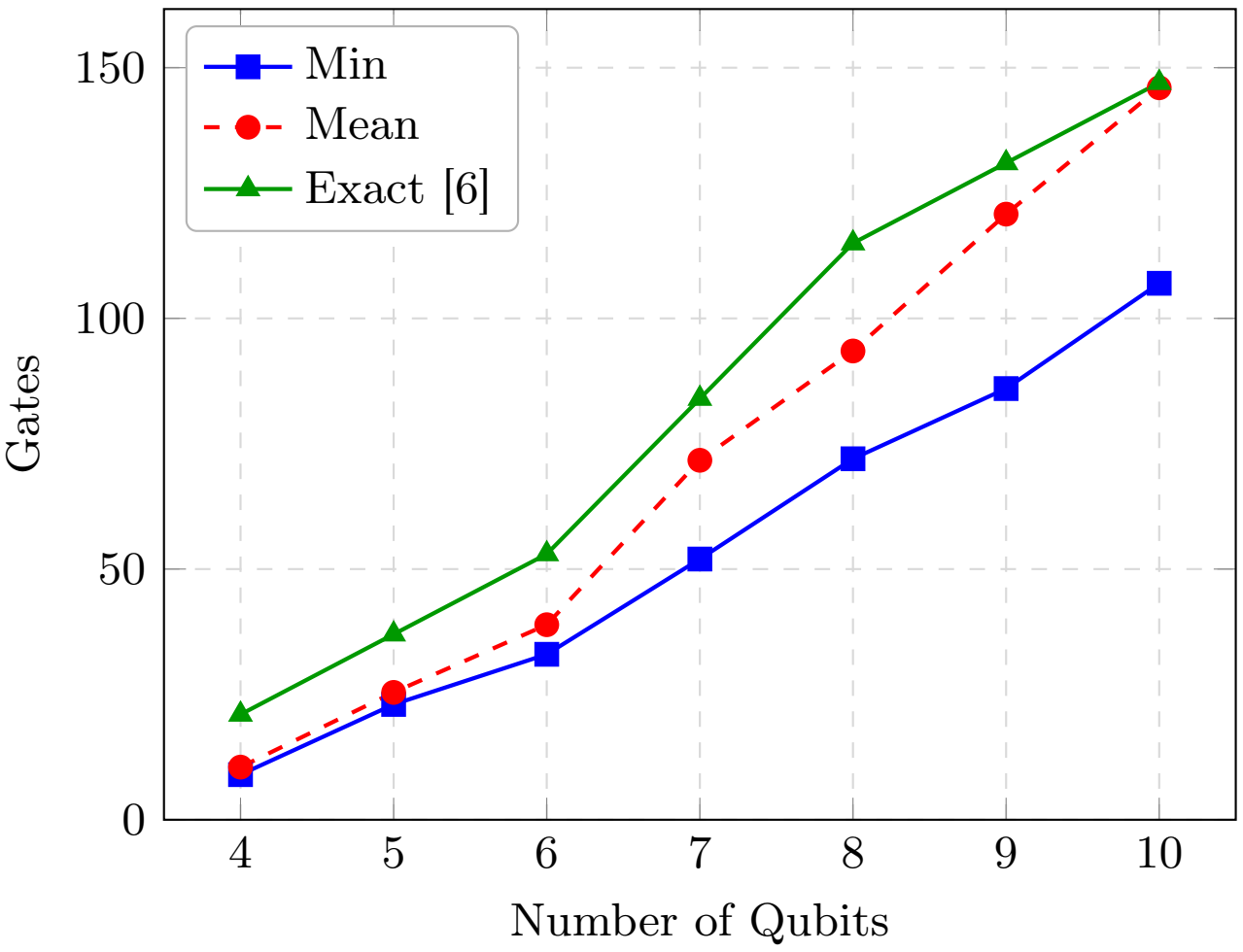

\begin{figure}[htbp]
\centering
\begin{tikzpicture}
\begin{axis}[wstate plot, xmin=3.5, xmax=10.5, xtick={4,5,...,10},
    ylabel={CNOTs}]
\addplot[st min] coordinates {
    (4,5) (5,10) (6,15) (7,22) (8,29)
    (9,34) (10,41)
};
\addplot[st mean] coordinates {
    (4,5) (5,10) (6,15) (7,23.6) (8,29)
    (9,34) (10,50.8)
};
\addplot[st svd] coordinates {
    (4,12) (5,22) (6,32) (7,44) (8,56)
    (9,66) (10,76)
};
\legend{Min, Mean, Exact~\cite{bartschi2022short}}
\end{axis}
\end{tikzpicture}
\caption{CNOT count for preparing the Dicke$_2$ state, compared with the exact construction of B\"artschi et al.~\cite{bartschi2022short}.}
\label{fig:dicke_state_cnots}
\end{figure}
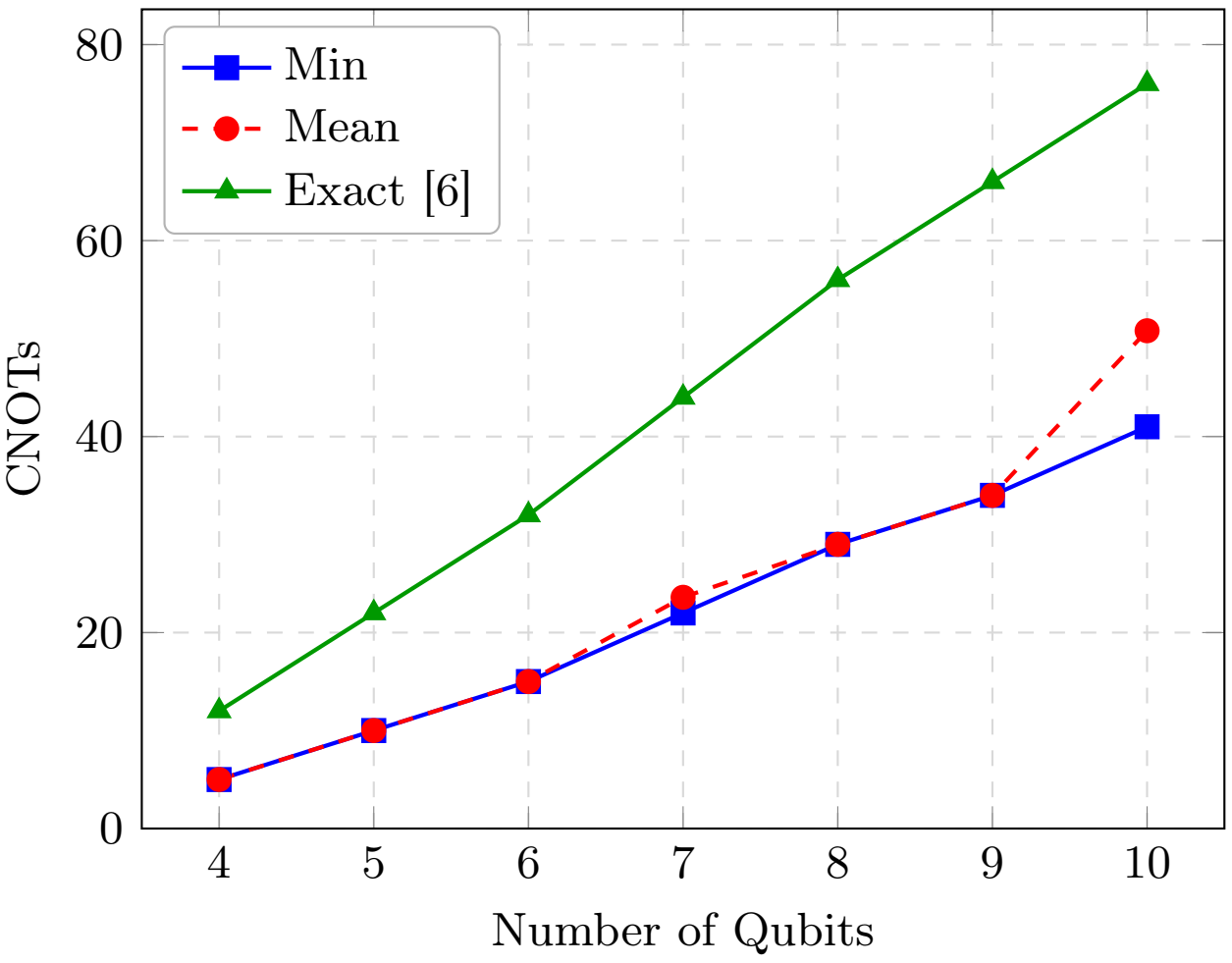

\begin{figure}[htbp]
\centering
\begin{tikzpicture}
\begin{axis}[wstate plot, xmin=3.5, xmax=10.5, xtick={4,5,...,10},
    ylabel={Depth}]
\addplot[st min] coordinates {
    (4,5) (5,15) (6,21) (7,22) (8,30)
    (9,37) (10,45)
};
\addplot[st mean] coordinates {
    (4,5.7) (5,15) (6,21) (7,30) (8,30)
    (9,37) (10,60)
};
\addplot[st svd] coordinates {
    (4,8) (5,12) (6,28) (7,45) (8,45)
    (9,61) (10,61)
};
\legend{Min, Mean, Exact~\cite{bartschi2022short}}
\end{axis}
\end{tikzpicture}
\caption{Circuit depth for preparing the Dicke$_2$ state, compared with the exact construction of B\"artschi et al.~\cite{bartschi2022short}.}
\label{fig:dicke_state_depth}
\end{figure}
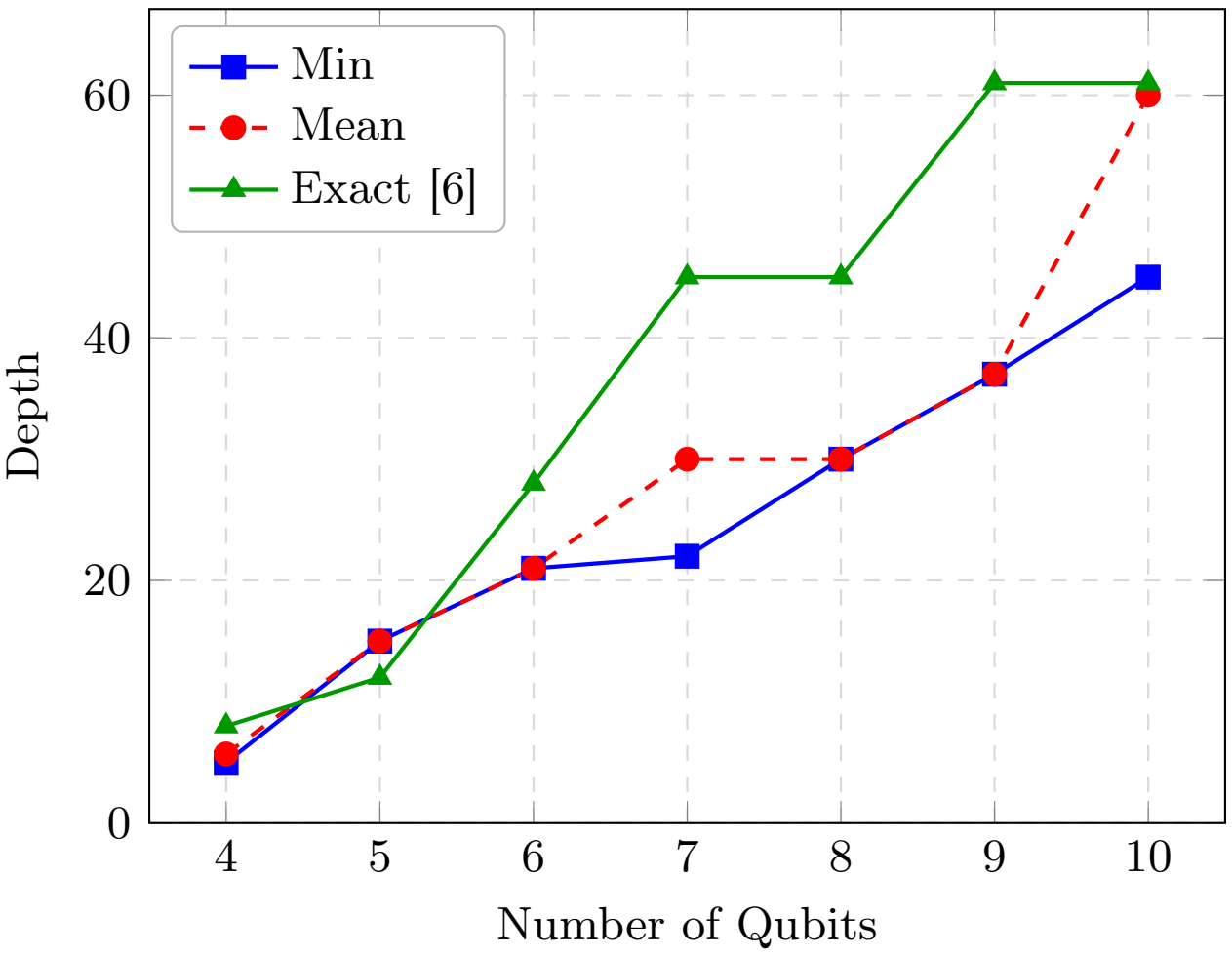

Figures~\ref{fig:dicke_state_gates},~\ref{fig:dicke_state_cnots}, and~\ref{fig:dicke_state_depth} present the results for Dicke$_2$ states, comparing the proposed method with the construction of B\"artschi et al.~\cite{bartschi2022short}. The best circuits discovered by the agent require fewer gates than the reference construction for every considered system size. With 10 qubits, for example, the proposed method requires 107 gates, compared with 147 for the reference method. The reduction is also substantial in terms of CNOTs count: the best circuit contains 41 CNOTs, compared with 76 in the exact method, corresponding to a reduction of approximately $46\%$.

However, unlike the results obtained for W states, the gap between the minimum and mean resource requirements increases with the number of qubits. At $n=10$, the mean gate count reaches 146, approaching the 147 gates required by the exact construction, while the mean CNOT count increases to $50.8$. These results indicate that, although the agent can discover circuits that outperform the reference method, consistently reaching solutions close to the best result becomes more difficult as the system size increases. This behavior is consistent with the longer training times observed for Dicke$_2$ states, for which the 3-day limit is reached from 8 qubits.

The circuit depth results further highlight the potential of the proposed approach. The best circuits exhibit greater depth than the exact method only at 5 qubits, where the depths are 15 and 12, respectively. From 7 qubits, the proposed method produces substantially shallower circuits, reaching a depth of 45 at 10 qubits, compared with 61 for the exact method. Nevertheless, the mean depth at 10 qubits is approximately 60, indicating that the improvements observed in the best circuits are not consistently achieved across training runs.

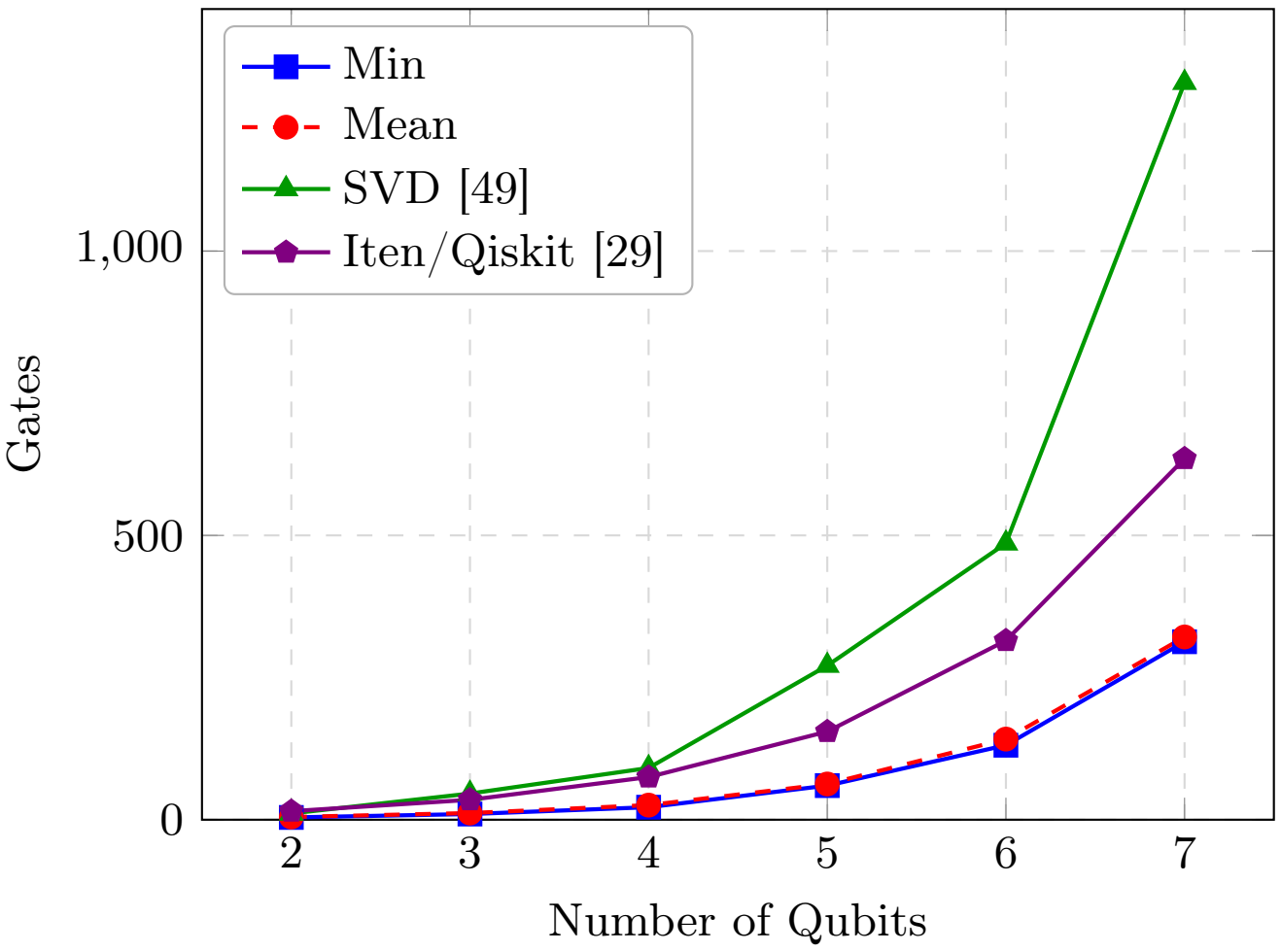
\begin{figure}[htbp]
\centering
\begin{tikzpicture}
\begin{axis}[wstate plot, xmin=1.5, xmax=7.5, xtick={2,3,...,7},
    ylabel={Gates}]
\addplot[st min] coordinates {
    (2,4) (3,10) (4,22) (5,60) (6,131) (7,313)
};
\addplot[st mean] coordinates {
    (2,4.8) (3,11.7) (4,25.7) (5,62.8) (6,141.8) (7,321.4)
};
\addplot[st svd] coordinates {
    (2,11) (3,46) (4,91) (5,271) (6,486) (7,1296)
};
\addplot[st iten] coordinates {
    (2,15) (3,35) (4,75) (5,155) (6,315) (7,635)
};
\legend{Min, Mean, SVD~\cite{plesch2011quantum}, Iten/Qiskit~\cite{iten2016quantum}}
\end{axis}
\end{tikzpicture}
\caption{Total gate count for preparing random states: minimum and mean over 10 runs of the proposed method, compared with the scheme of Plesch and Brukner~\cite{plesch2011quantum} and the Iten et al. decomposition as implemented in Qiskit~\cite{iten2016quantum}.}
\label{fig:random_state_gates}
\end{figure}

\begin{figure}[htbp]
\centering
\begin{tikzpicture}
\begin{axis}[wstate plot, xmin=1.5, xmax=7.5, xtick={2,3,...,7},
    ylabel={CNOTs}]
\addplot[st mean] coordinates {
    (2,1) (3,2.6) (4,6.1) (5,13) (6,34.6) (7,88.8)
};
\addplot[st min] coordinates {
    (2,1) (3,2) (4,5) (5,15.37) (6,33) (7,79)
};
\addplot[st svd] coordinates {
    (2,1) (3,4) (4,9) (5,26) (6,47) (7,126)
};
\addplot[st iten] coordinates {
    (2,1) (3,4) (4,11) (5,26) (6,57) (7,120)
};
\legend{Min, Mean, SVD~\cite{plesch2011quantum}, Iten/Qiskit~\cite{iten2016quantum}}
\end{axis}
\end{tikzpicture}
\caption{CNOT count for preparing random states, compared with Plesch and Brukner~\cite{plesch2011quantum} and
Iten et al.~\cite{iten2016quantum}.}
\label{fig:random_state_cnots}
\end{figure}
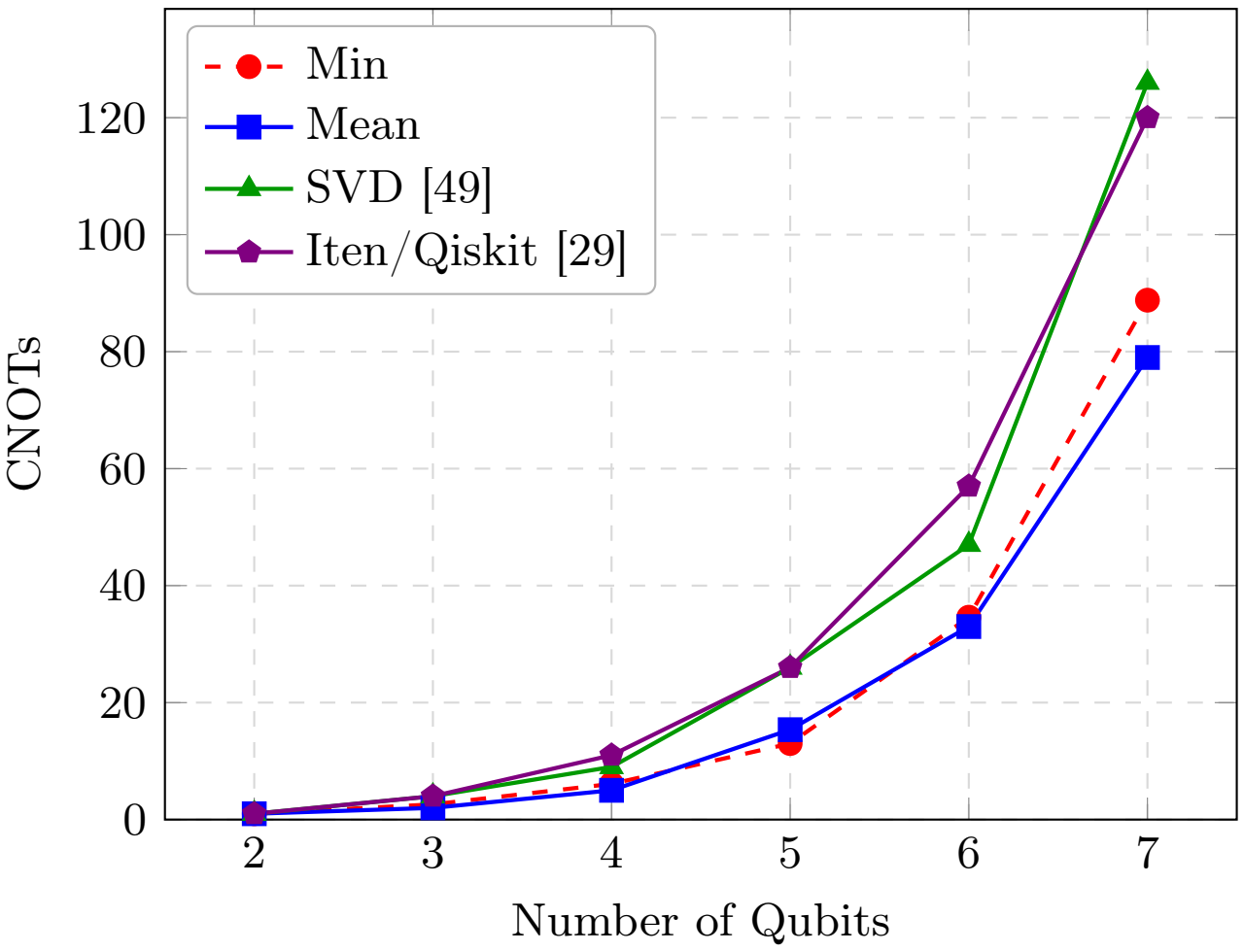

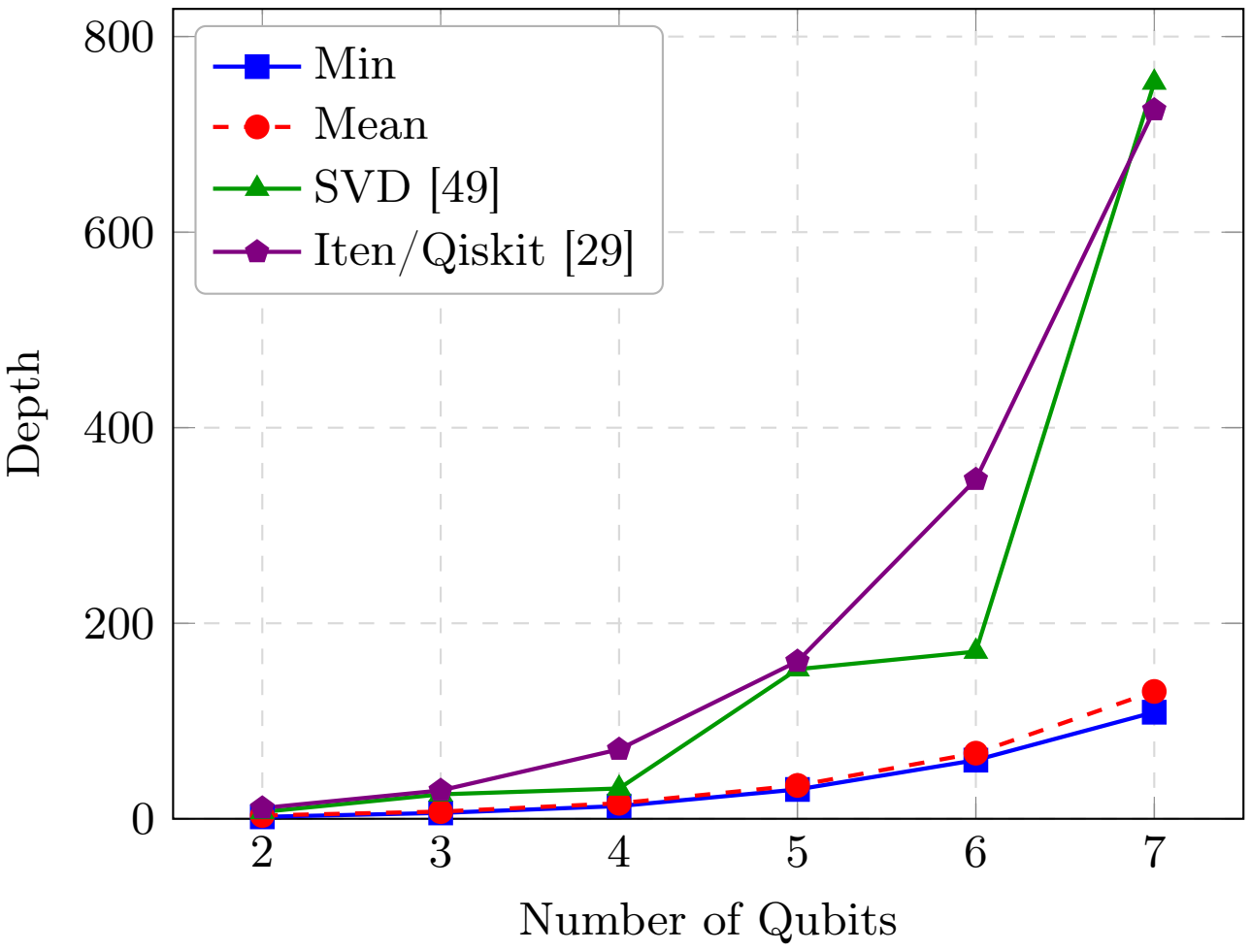
\begin{figure}[htbp]
\centering
\begin{tikzpicture}
\begin{axis}[wstate plot, xmin=1.5, xmax=7.5, xtick={2,3,...,7},
    ylabel={Depth}]
\addplot[st min] coordinates {
    (2,2) (3,6) (4,13) (5,30) (6,60) (7,109)
};
\addplot[st mean] coordinates {
    (2,3.375) (3,7.375) (4,15.875) (5,34.125) (6,67.125) (7,130.25)
};
\addplot[st svd] coordinates {
    (2,7) (3,25) (4,31) (5,153) (6,171) (7,753)
};
\addplot[st iten] coordinates {
    (2,11) (3,29) (4,71) (5,161) (6,347) (7,725)
};
\legend{Min, Mean, SVD~\cite{plesch2011quantum}, Iten/Qiskit~\cite{iten2016quantum}}
\end{axis}
\end{tikzpicture}
\caption{Circuit depth for preparing random states, compared with Plesch and Brukner~\cite{plesch2011quantum} and
Iten et al.~\cite{iten2016quantum}.}
\label{fig:random_state_depth}
\end{figure}

Figures~\ref{fig:random_state_gates},~\ref{fig:random_state_cnots}, and~\ref{fig:random_state_depth} report the results for random state, comparing the method proposed by Plesch and Brukner~\cite{plesch2011quantum} and the decomposition proposed by Iten et al.~\cite{iten2016quantum}, as implemented in Qiskit. Results for both algorithms have been taken using the qclib package~\cite{Araujo_Quantum_computing_library_2023}. Since random states generally lack the structural properties that can be exploited for predefined state families, their preparation becomes increasingly demanding as the number of qubits grows. Nevertheless, the proposed method achieves substantial reductions in resource requirements compared with both reference approaches.

With 7 qubits, the best circuit discovered by the agent contains 313 gates, approximately half the 635 gates required by the method of Iten and less than one quarter of the 1296 gates required by the Plesch and Brukner scheme. The advantage is even more pronounced in terms of circuit depth: the proposed circuit has a depth of 109, compared with 725 and 753 for the two reference methods, respectively. This corresponds to an approximately sevenfold reduction in depth. The number of CNOTs is comparable to that of the reference methods for smaller systems and becomes lower starting from 4 qubits. With 7 qubits, the proposed circuits contain approximately $79\sim89$ CNOTs, compared with 120 for the method of Iten and 127 for the Plesch and Brukner construction.

However, these resource reductions must be interpreted while taking into account the approximation error. Unlike the reference methods, which perform exact state preparation, the agent is trained to reach a distance threshold of $10^{-2}$. Consequently, the comparison evaluated the trade-off between circuit complexity and preparation accuracy rather than comparing methods under identical exactness requirements. In particular, approximate state preparation allows the agent to neglect sufficiently small contributions to the target state that may otherwise require additional gates to reproduce. This distinction is especially relevant for random states, for which the resources required for exact preparation increase rapidly with system size. The observed reductions, therefore, demonstrate the potential of reinforcement learning to identify compact approximate circuits, although they should not be interpreted as evidence that the same reductions would necessarily be achievable under an exact preparation constraint.

An additional important result is that, for all circuits discovered by the agent for the W state preparation, performing one additional training step reduces the approximation error to $10^{-14}$.

\subsection{Comparison on Noisy Simulation}

Figure~\ref{fig:noise_random} compares the fidelity of random state circuits under noise on two IBM quantum devices using fake backends: \texttt{ibm\_fez}, which is based on the Heron architecture, and \texttt{ibm\_sherbrooke}, which is based on the Eagle architecture. The circuits discovered by the proposed agent are compared with those obtained using the decomposition of Iten et al.~\cite{iten2016quantum}, as implemented in Qiskit. 

For $n=2$ and $n=3$, the two approaches achieve similar fidelities. At $n=2$, the Iten decomposition performs slightly better, as it provides an exact state preparation, whereas the agent's circuit may retain a residual approximation error due to the $10^{-2}$ distance threshold used during training. From 4 qubits, however, circuits produced by the agent achieve consistently higher fidelities on both devices. At 5 qubits, the fidelity increases from $0.64$ to $0.74$ on \texttt{ibm\_fez} and from $0.42$ to $0.59$ on \texttt{ibm\_sherbrooke}. The advantage persists with 6 qubits, where the agent achieves fidelities of $0.47$ and $0.22$ on the two devices, respectively, compared with $0.39$ and $0.13$ for the Qiskit algorithm.

These results are consistent with the reductions in CNOT count and circuit depth reported in Figures~\ref{fig:random_state_cnots} and~\ref{fig:random_state_depth}. In particular, the lower complexity of the circuit produced by the agent appears to compensate for the approximation error introduced during training, resulting in greater robustness to hardware noise. 

\pgfplotsset{
  st rl heron/.style ={color=blue,   mark=square*,   thick},
  st ibm heron/.style={color=orange, mark=triangle*, thick},
  st rl eagle/.style ={color=blue,   mark=square,    thick, dashed, mark options={solid}},
  st ibm eagle/.style={color=orange, mark=triangle,  thick, dashed, mark options={solid}},
  st mixed/.style    ={color=gray,   thick, densely dotted},
  err/.style={error bars/y dir=both, error bars/y explicit},
}
 
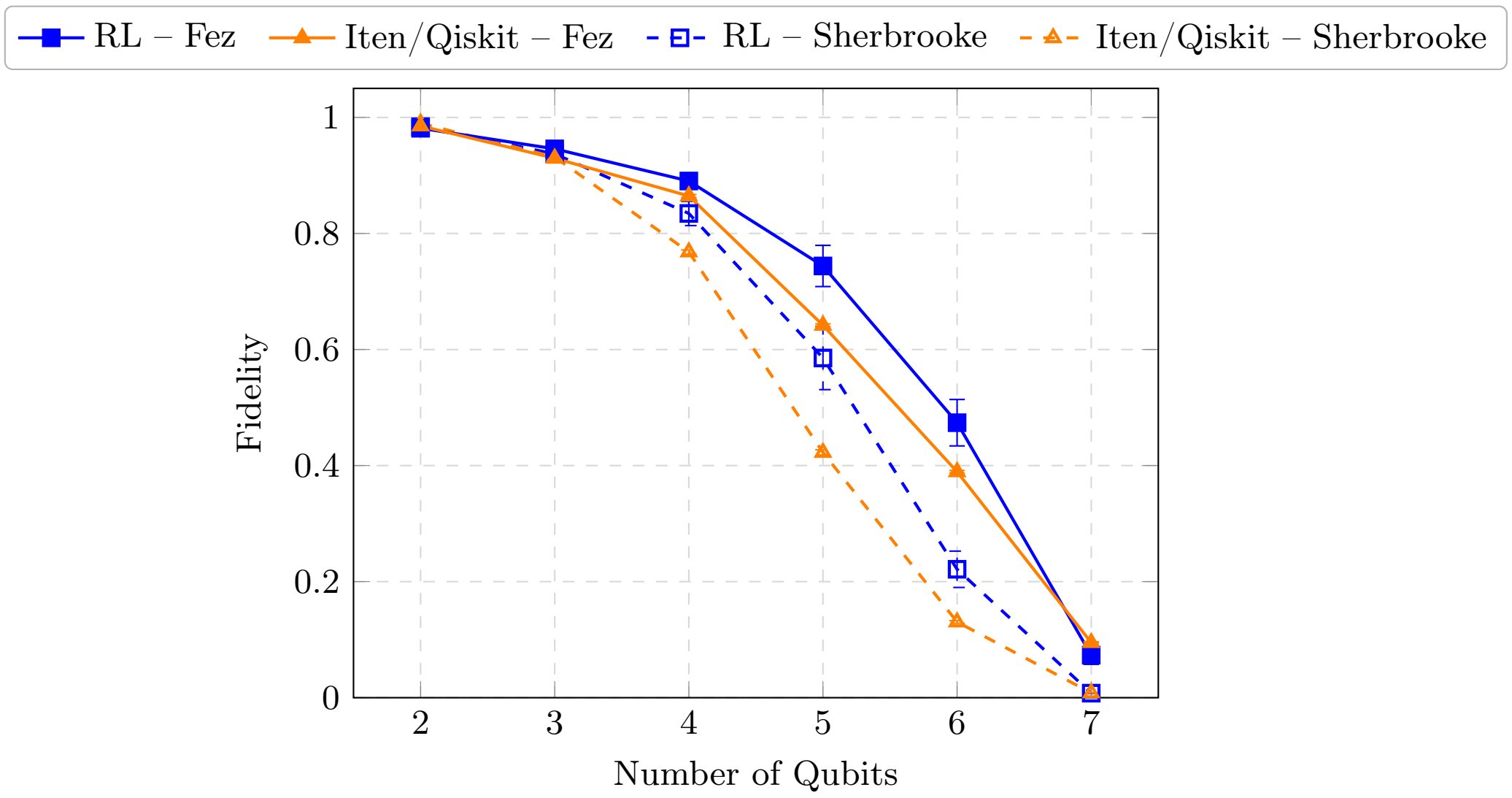
\begin{figure}[htbp]
\centering
\begin{tikzpicture}
\begin{axis}[
    width=0.5\linewidth,
    height=0.4\linewidth,
    xlabel={Number of Qubits},
    ylabel={Fidelity},
    xmin=1.5, xmax=7.5,
    xtick={2,3,...,7},
    ymin=0, ymax=1.05,
    grid=major,
    grid style={dashed, gray!30},
    tick label style={font=\small},
    label style={font=\small},
    legend style={font=\small, at={(0.5,1.03)}, anchor=south,
                  legend columns=4, draw=gray!60, rounded corners=2pt,
                  /tikz/every even column/.append style={column sep=6pt}},
    legend cell align=left,
]
 
\addlegendimage{st rl heron}  \addlegendentry{RL -- Fez}
\addlegendimage{st ibm heron} \addlegendentry{Iten/Qiskit -- Fez}
\addlegendimage{st rl eagle}  \addlegendentry{RL -- Sherbrooke}
\addlegendimage{st ibm eagle} \addlegendentry{Iten/Qiskit -- Sherbrooke}
 
\addplot[st rl eagle, err, forget plot] coordinates {
    (2,0.9841) +- (0,0.0043)  (3,0.9372) +- (0,0.0124)  (4,0.8345) +- (0,0.0209)
    (5,0.5854) +- (0,0.0545)  (6,0.2213) +- (0,0.0313)  (7,0.0078) +- (0,0.0000)
};
\addplot[st ibm eagle, err, forget plot] coordinates {
    (2,0.9899) +- (0,0.0004)  (3,0.9316) +- (0,0.0025)  (4,0.7681) +- (0,0.0035)
    (5,0.4227) +- (0,0.0045)  (6,0.1305) +- (0,0.0023)  (7,0.0083) +- (0,0.0001)
};
\addplot[st rl heron, err, forget plot] coordinates {
    (2,0.9813) +- (0,0.0049)  (3,0.9458) +- (0,0.0132)  (4,0.8904) +- (0,0.0114)
    (5,0.7440) +- (0,0.0355)  (6,0.4739) +- (0,0.0400)  (7,0.0733) +- (0,0.0158)
};
\addplot[st ibm heron, err, forget plot] coordinates {
    (2,0.9853) +- (0,0.0008)  (3,0.9296) +- (0,0.0029)  (4,0.8646) +- (0,0.0025)
    (5,0.6418) +- (0,0.0024)  (6,0.3893) +- (0,0.0023)  (7,0.0949) +- (0,0.0014)
};

\end{axis}
\end{tikzpicture}
\caption{Fidelity of random state circuits under noise on fake \texttt{ibm\_fez} (solid) and fake \texttt{ibm\_sherbrooke} (dashed). The circuits found by the agent (RL) are compared with the decomposition of Iten et al.~\cite{iten2016quantum} as implemented in Qiskit. Points show the mean and error bars the standard deviation over 10 runs.}
\label{fig:noise_random}
\end{figure}

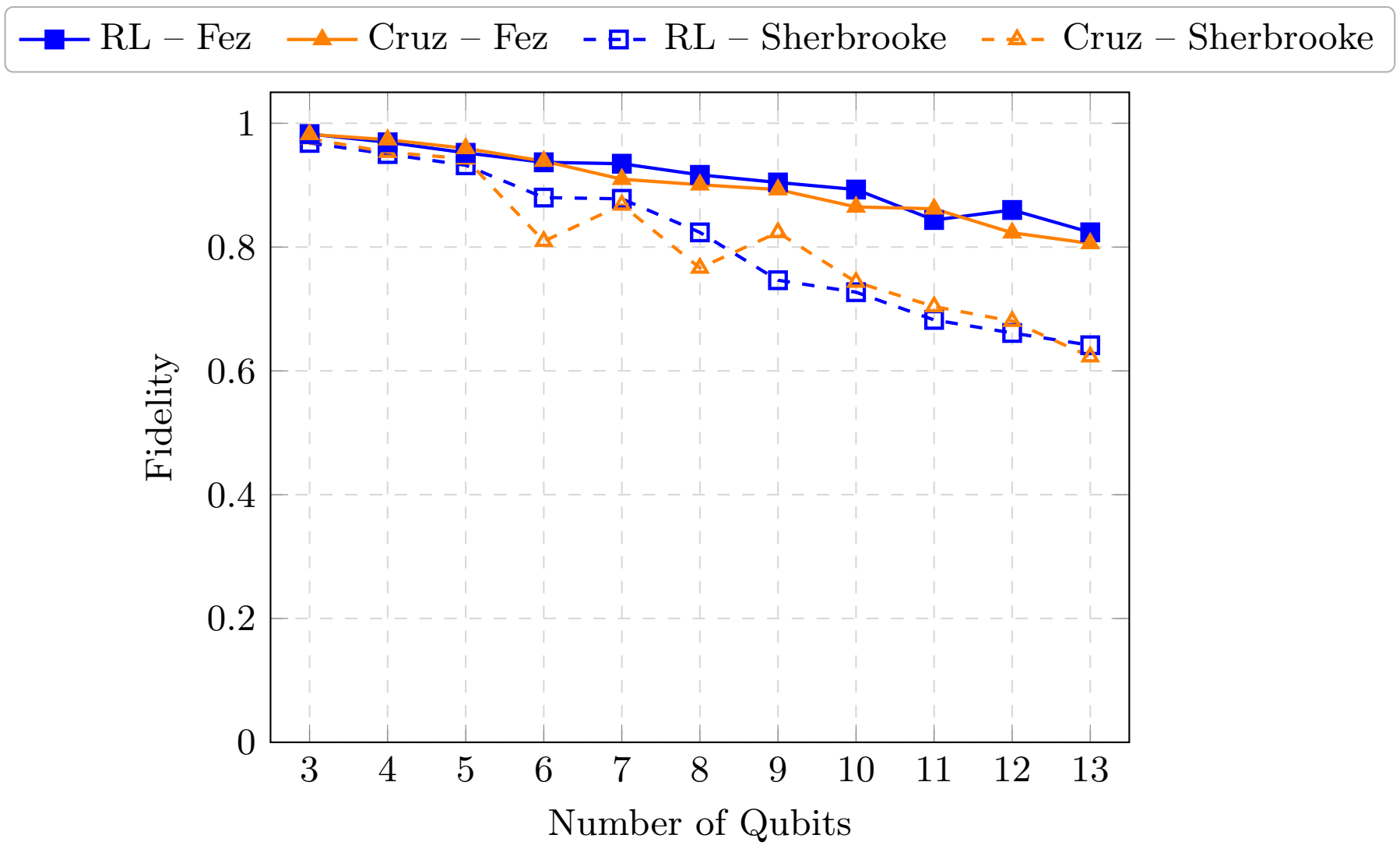
\begin{figure}[htbp]
\centering
\begin{tikzpicture}
\begin{axis}[
    width=0.5\linewidth,
    height=0.4\linewidth,
    xlabel={Number of Qubits},
    ylabel={Fidelity},
    xmin=2.5, xmax=13.5,
    xtick={2,3,...,14},
    ymin=0, ymax=1.05,
    grid=major,
    grid style={dashed, gray!30},
    tick label style={font=\small},
    label style={font=\small},
    legend style={font=\small, at={(0.5,1.03)}, anchor=south,
                  legend columns=4, draw=gray!60, rounded corners=2pt,
                  /tikz/every even column/.append style={column sep=6pt}},
    legend cell align=left,
]
 
\addlegendimage{st rl heron}  \addlegendentry{RL -- Fez}
\addlegendimage{st ibm heron} \addlegendentry{Cruz -- Fez}
\addlegendimage{st rl eagle}  \addlegendentry{RL -- Sherbrooke}
\addlegendimage{st ibm eagle} \addlegendentry{Cruz -- Sherbrooke}

\addplot[st rl eagle, err, forget plot] coordinates {
    (3,0.9682)  (4,0.9502) (5,0.9321)  (6,0.8799)   (7,0.8779) (8,0.8237)  (9,0.7464) (10,0.7271) (11,0.6823) (12,0.6612) (13,0.6414)
};
\addplot[st ibm eagle, err, forget plot] coordinates {
    (3,0.9752)  (4,0.9533)
    (5,0.9426) (6,0.8094)  (7,0.8681)  (8,0.7662) (9,0.8237) (10,0.7435)  (11,0.7039)  (12,0.6802) (13,0.6229) 
};
\addplot[st rl heron, err, forget plot] coordinates {
    (3,0.9825)  (4,0.9693) 
    (5,0.9522)  (6,0.9369)  (7,0.9346)  (8,0.9166) (9,0.9043) (10,0.8929) (11,0.8437)  (12,0.8599)  (13,0.8238)
};
\addplot[st ibm heron, err, forget plot] coordinates {
    (3,0.9820) (4,0.9734) 
    (5,0.9594)   (6,0.9388)   (7,0.9096) (8,0.9007) (9,0.8928)  (10,0.8648)  (11,0.8618)  (12,0.8231) (13,0.8059)
};

\end{axis}
\end{tikzpicture}
\caption{Fidelity of W state circuits under noise on fake \texttt{ibm\_fez} (solid) and fake \texttt{ibm\_sherbrooke} (dashed). The circuits found by the agent (RL) are compared with the exact method of Cruz et al.~\cite{cruz2019efficient}. Points show the mean over 10 runs.}
\label{fig:noise_w}
\end{figure}

\begin{figure}[htbp]
\centering
\begin{tikzpicture}
\begin{axis}[
    width=0.5\linewidth,
    height=0.4\linewidth,
    xlabel={Number of Qubits},
    ylabel={Fidelity},
    xmin=2.5, xmax=10.5,
    xtick={2,3,...,11},
    ymin=0, ymax=1.05,
    grid=major,
    grid style={dashed, gray!30},
    tick label style={font=\small},
    label style={font=\small},
    legend style={font=\small, at={(0.5,1.03)}, anchor=south,
                  legend columns=4, draw=gray!60, rounded corners=2pt,
                  /tikz/every even column/.append style={column sep=6pt}},
    legend cell align=left,
]
 
\addlegendimage{st rl heron}  \addlegendentry{RL -- Fez}
\addlegendimage{st ibm heron} \addlegendentry{B\"artschi -- Fez}
\addlegendimage{st rl eagle}  \addlegendentry{RL -- Sherbrooke}
\addlegendimage{st ibm eagle} \addlegendentry{B\"artschi -- Sherbrooke}
 
\addplot[st rl eagle, err, forget plot] coordinates {
    (4,0.9281)  (5,0.8479)   (6,0.7028)   (7,0.6164)  (8,0.5712) (9,0.4424)  (10,0.3041)
};
\addplot[st ibm eagle, err, forget plot] coordinates {
    (4,0.9083) (5,0.8169)   (6,0.7455)  (7,0.5031) (8,0.4607)  (9,0.3851)  (10,0.3412) 
};
\addplot[st rl heron, err, forget plot] coordinates {
    (4,0.9644)  (5,0.9271)  (6,0.8782)  (7,0.8208) (8,0.7743) (9,0.7237) (10,0.6018) 
};
\addplot[st ibm heron, err, forget plot] coordinates {
    (4,0.9397) (5,0.8957)  (6,0.8543)  (7,0.7846)  (8,0.7185) (9,0.6837) (10,0.6399) 
};

\end{axis}
\end{tikzpicture}
\caption{Fidelity of Dicke state circuits under noise on fake \texttt{ibm\_fez} (solid) and \texttt{ibm\_sherbrooke} (dashed). The circuits found by the agent (RL) are compared with the exact method of B\"artschi et al.~\cite{bartschi2022short}. Points show the mean over 10 runs.}
\label{fig:noise_dicke}
\end{figure}
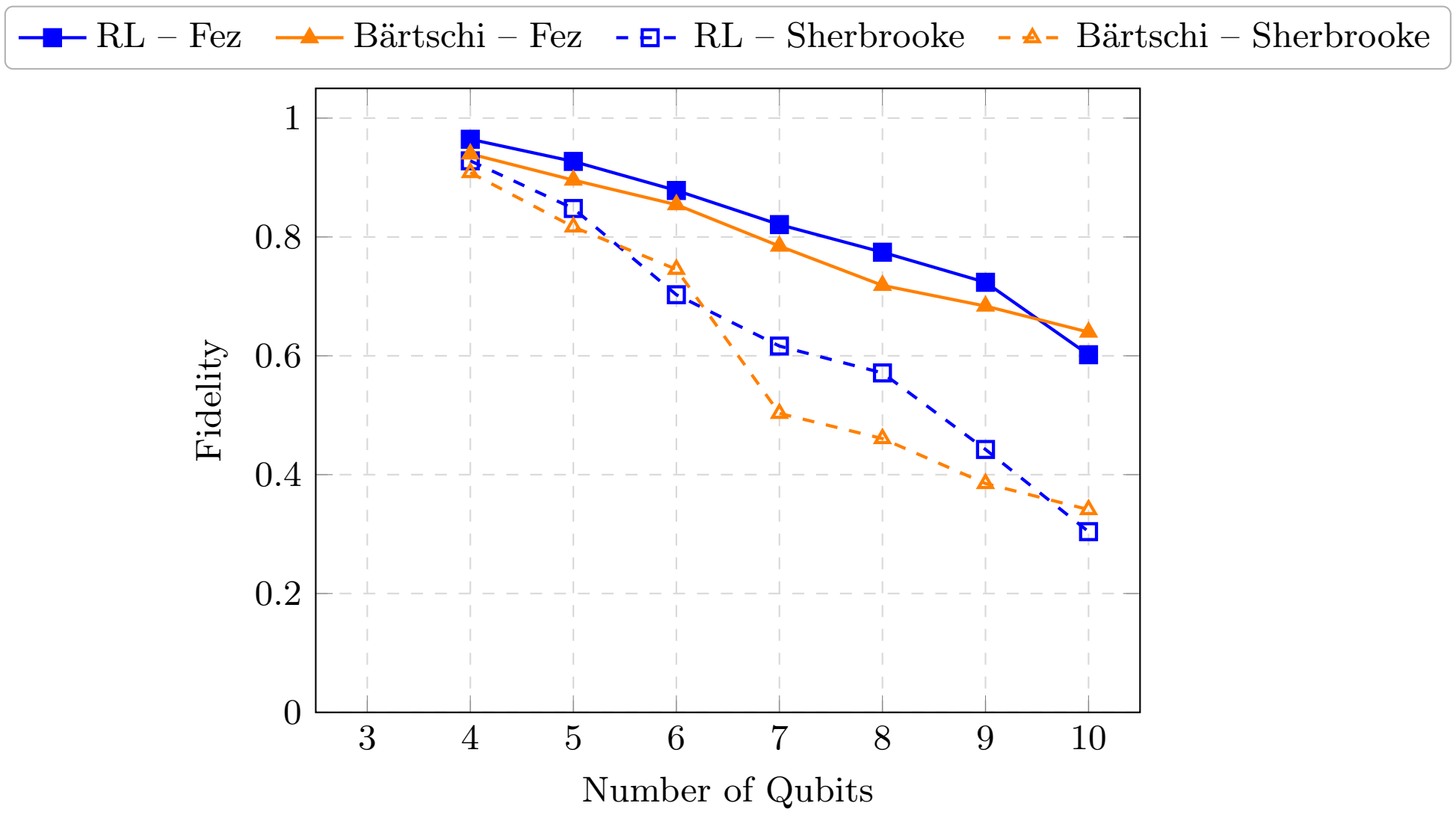

Figures~\ref{fig:noise_w} and~\ref{fig:noise_dicke} extend the noisy-fidelity analysis to W and Dicke$_2$ states, respectively, using the same fake backends. In contrast to generic state preparation methods, the exact methods exploit the specific structure of the target states: the construction proposed by Cruz et al.~\cite{cruz2019efficient} is used for W states, while that of B\"artschi et al.~\cite{bartschi2022short} is used for Dicke states.

For W states, the two approaches achieve comparable fidelities on \texttt{ibm\_fez} up to 6 qubits, with a slight advantage for the exact construction. For systems with 7 or more qubits, however, the agent generally achieves higher fidelities, with the exception of 11 qubits. For instance, with 10 qubits, the fidelity increases from $0.86$ to $0.89$, while with 12 qubits it rises from $0.82$ to $0.86$. The results on \texttt{ibm\_sherbrooke} exhibit a different trend. The circuits generated by the agent are more robust for system sizes between 6 and 8 qubits, reaching a fidelity of $0.82$ at 8 qubits, compared with $0.77$ for the exact method. From 9 qubits, however, the method of Cruz et al. achieves slightly higher fidelities, with differences of approximately $0.02$. 

A similar comparison for Dicke$_2$ states reveals that the agent achieves higher fidelities on \texttt{ibm\_fez} from 4 to 9 qubits, with improvements between $0.02$ and $0.06$. The advantage is generally more pronounced on \texttt{ibm\_sherbrooke}, where the improvement reaches $0.11$ at both 7 and 8 qubits. At 10 qubits, however, the construction proposed by B\"artschi et al. achieves higher fidelities on both devices.

Overall, these findings reinforce the results observed for random states. The circuits discovered by the agent can offer greater robustness to hardware noise with a large reduction in gate count and circuit depth compared to the exact method. However, this advantage diminishes when state specific exact constructions achieve comparable circuit complexity or when the agent fails to consistently identify sufficiently compact solutions. These findings highlight the importance of considering circuit complexity, approximation accuracy, and hardware connectivity jointly when evaluating the effectiveness of RL-based quantum state preparation under realistic noise conditions.

\section{Conclusion}\label{concl}
In this work, a novel algorithm for QSP is provided. The approach is based on reinforcement learning and, in particular, employs an agent built upon the PPO algorithm and the Actor-Critic architecture combined with curriculum learning.

The objective of the agent is to iteratively construct the parameterized quantum circuit to produce the target state given as input. This is performed by appending a new gate to the circuit at each step. The action space consists of the three single-qubit rotations ($R_x$, $R_y$, and $R_z$), and the CNOT gate. When a new action is performed, short training on the PQC is conducted to find the optimal configuration.

The new framework is evaluated on W states of up to 13 qubits, Dicke$_2$ states of up to 10 qubits, and random states of up to 7 qubits. The generated circuits are analyzed in terms of total gate count, CNOT count, and circuit depth, and their complexity is compared with that of several exact state preparation methods. The infidelity threshold that must be reached by the agent is $10^{-2}$.

The results indicate that the agent can identify circuits with lower gate counts than those produced by the considered exact methods. This reduction in circuit complexity, however, is obtained because the distance reached is only $10^{-2}$. Nevertheless, this reduction in fidelity does not translate into worse performance under noisy simulations. Indeed, the reduced gate count and circuit depth limit noise accumulation, compensating for the approximation error and resulting in comparable or even better performance in the presence of noise. Furthermore, the results reveal a decline in performance as the number of qubits increases. This behavior can be attributed to the exponential growth of the search space and the increasing complexity of the circuits required to represent the target states.

Several directions remain to be explored in future work. First, the inner VQC optimization loop will be removed, allowing the agent to learn both the gate sequence and the associated circuit parameters directly. This modification is intended to reduce computational overhead and potentially improve the stability of the discovery process. Furthermore, the framework will be extended to a larger number of qubits to further assess its scalability. Moreover, the gate set and qubit connectivity derived from the hardware should be tested, with the aim of generating circuits that can be executed directly on quantum devices with minimal or no additional compilation and transpilation. Finally, the reward function will be reformulated to take into account the noisy fidelity, evaluated using noise models rather than ideal simulations. This modification would enable the agent to optimize not only state preparation accuracy but also circuit robustness against hardware noise, potentially yielding solutions better suited for execution on real hardware.

\section*{Acknowledgments}
This research benefits from the HPC (High Performance Computing) facility of the University of Parma, Italy.

\section*{Conflicts of Interest}

The authors declare no conflicts of interest.

\section*{Data Availability Statement}

The code is available via Github at \url{https://github.com/qslab-unipr/CL-PPO_QSP}.

\bibliographystyle{plain}
\bibliography{wileyNJD-Chicago}

@article{biamonte2017quantum,
  title={Quantum machine learning},
  author={Biamonte, Jacob and Wittek, Peter and Pancotti, Nicola and Rebentrost, Patrick and Wiebe, Nathan and Lloyd, Seth},
  journal={Nature},
  volume={549},
  number={7671},
  pages={195--202},
  year={2017},
  publisher={Nature Publishing Group UK London}
}

@article{rath2024quantum,
  title={Quantum data encoding: A comparative analysis of classical-to-quantum mapping techniques and their impact on machine learning accuracy},
  author={Rath, Minati and Date, Hema},
  journal={EPJ Quantum Technology},
  volume={11},
  number={1},
  pages={72},
  year={2024},
  publisher={Springer}
}

@article{low2017optimal,
  title={Optimal Hamiltonian simulation by quantum signal processing},
  author={Low, Guang Hao and Chuang, Isaac L},
  journal={Physical review letters},
  volume={118},
  number={1},
  pages={010501},
  year={2017},
  publisher={APS}
}

@article{berry2018improved,
  title={Improved techniques for preparing eigenstates of fermionic Hamiltonians},
  author={Berry, Dominic W and Kieferov{\'a}, M{\'a}ria and Scherer, Artur and Sanders, Yuval R and Low, Guang Hao and Wiebe, Nathan and Gidney, Craig and Babbush, Ryan},
  journal={npj Quantum Information},
  volume={4},
  number={1},
  pages={22},
  year={2018},
  publisher={Nature Publishing Group UK London}
}

@article{harrow2009quantum,
  title={Quantum algorithm for linear systems of equations},
  author={Harrow, Aram W and Hassidim, Avinatan and Lloyd, Seth},
  journal={Physical review letters},
  volume={103},
  number={15},
  pages={150502},
  year={2009},
  publisher={APS}
}

@article{bravo2023variational,
  title={Variational quantum linear solver},
  author={Bravo-Prieto, Carlos and LaRose, Ryan and Cerezo, Marco and Subasi, Yigit and Cincio, Lukasz and Coles, Patrick J},
  journal={Quantum},
  volume={7},
  pages={1188},
  year={2023},
  publisher={Verein zur F{\"o}rderung des Open Access Publizierens in den Quantenwissenschaften}
}

@article{fomichev2024initial,
  title={Initial state preparation for quantum chemistry on quantum computers},
  author={Fomichev, Stepan and Hejazi, Kasra and Zini, Modjtaba Shokrian and Kiser, Matthew and Fraxanet, Joana and Casares, Pablo Antonio Moreno and Delgado, Alain and Huh, Joonsuk and Voigt, Arne-Christian and Mueller, Jonathan E and others},
  journal={PRX Quantum},
  volume={5},
  number={4},
  pages={040339},
  year={2024},
  publisher={APS}
}

@article{grover2002creating,
  title={Creating superpositions that correspond to efficiently integrable probability distributions},
  author={Grover, Lov and Rudolph, Terry},
  journal={arXiv preprint quant-ph/0208112},
  year={2002}
}

@article{bergholm2005quantum,
  title={Quantum circuits with uniformly controlled one-qubit gates},
  author={Bergholm, Ville and Vartiainen, Juha J and M{\"o}tt{\"o}nen, Mikko and Salomaa, Martti M},
  journal={Physical Review A—Atomic, Molecular, and Optical Physics},
  volume={71},
  number={5},
  pages={052330},
  year={2005},
  publisher={APS}
}

@article{plesch2011quantum,
  title={Quantum-state preparation with universal gate decompositions},
  author={Plesch, Martin and Brukner, {\v{C}}aslav},
  journal={Physical Review A—Atomic, Molecular, and Optical Physics},
  volume={83},
  number={3},
  pages={032302},
  year={2011},
  publisher={APS}
}

@article{mottonen2006decompositions,
  title={Decompositions of general quantum gates},
  author={M{\"o}tt{\"o}nen, Mikka and Vartiainen, Juha J},
  journal={Trends in quantum computing research},
  pages={149--172},
  year={2006},
  publisher={Nova Publishers New York}
}

@article{iten2016quantum,
  title={Quantum circuits for isometries},
  author={Iten, Raban and Colbeck, Roger and Kukuljan, Ivan and Home, Jonathan and Christandl, Matthias},
  journal={Physical Review A},
  volume={93},
  number={3},
  pages={032318},
  year={2016},
  publisher={APS}
}

@inproceedings{niemann2016logic,
  title={Logic synthesis for quantum state generation},
  author={Niemann, Philipp and Datta, Rhitam and Wille, Robert},
  booktitle={2016 IEEE 46th International Symposium on Multiple-Valued Logic (ISMVL)},
  pages={247--252},
  year={2016},
  organization={IEEE}
}

@article{zhao2019state,
  title={State preparation based on quantum phase estimation},
  author={Zhao, Jian and Wu, Yu-Chun and Guo, Guang-Can and Guo, Guo-Ping},
  journal={arXiv preprint arXiv:1912.05335},
  year={2019}
}

@inproceedings{mozafari2020automatic,
  title={Automatic uniform quantum state preparation using decision diagrams},
  author={Mozafari, Fereshte and Soeken, Mathias and Riener, Heinz and De Micheli, Giovanni},
  booktitle={2020 IEEE 50th International Symposium on Multiple-Valued Logic (ISMVL)},
  pages={170--175},
  year={2020},
  organization={IEEE}
}

@article{hong2026advancing,
  title={Advancing quantum state preparation using decision diagram with local invertible maps},
  author={Hong, Xin and Dai, Aochu and Li, Chenjian and Li, Sanjiang and Ying, Shenggang and Ying, Mingsheng},
  journal={IEEE Transactions on Computer-Aided Design of Integrated Circuits and Systems},
  year={2026},
  publisher={IEEE}
}

@article{ramacciotti2024simple,
  title={Simple quantum algorithm to efficiently prepare sparse states},
  author={Ramacciotti, Debora and Lefterovici, Andreea I and Rotundo, Antonio F},
  journal={Physical Review A},
  volume={110},
  number={3},
  pages={032609},
  year={2024},
  publisher={APS}
}

@article{mao2024toward,
  title={Toward optimal circuit size for sparse quantum state preparation},
  author={Mao, Rui and Tian, Guojing and Sun, Xiaoming},
  journal={Physical Review A},
  volume={110},
  number={3},
  pages={032439},
  year={2024},
  publisher={APS}
}

@article{zhang2021generic,
  title={Generic detection-based error mitigation using quantum autoencoders},
  author={Zhang, Xiao-Ming and Kong, Weicheng and Farooq, Muhammad Usman and Yung, Man-Hong and Guo, Guoping and Wang, Xin},
  journal={Physical Review A},
  volume={103},
  number={4},
  pages={L040403},
  year={2021},
  publisher={APS}
}

@article{rosenthal2021query,
  title={Query and depth upper bounds for quantum unitaries via grover search},
  author={Rosenthal, Gregory},
  journal={arXiv preprint arXiv:2111.07992},
  year={2021}
}

@article{sun2023asymptotically,
  title={Asymptotically optimal circuit depth for quantum state preparation and general unitary synthesis},
  author={Sun, Xiaoming and Tian, Guojing and Yang, Shuai and Yuan, Pei and Zhang, Shengyu},
  journal={IEEE Transactions on Computer-Aided Design of Integrated Circuits and Systems},
  volume={42},
  number={10},
  pages={3301--3314},
  year={2023},
  publisher={IEEE}
}

@article{li2024nearly,
  title={Nearly optimal circuit size for sparse quantum state preparation},
  author={Li, Lvzhou and Luo, Jingquan},
  journal={arXiv preprint arXiv:2406.16142},
  year={2024}
}

@article{benedetti2019parameterized,
  title={Parameterized quantum circuits as machine learning models},
  author={Benedetti, Marcello and Lloyd, Erika and Sack, Stefan and Fiorentini, Mattia},
  journal={Quantum science and technology},
  volume={4},
  number={4},
  pages={043001},
  year={2019},
  publisher={IOP Publishing}
}

@article{hai2023variational,
  title={Variational preparation of entangled states on quantum computers},
  author={Hai, Vu Tuan and Viet, Nguyen Tan and Ho, Le Bin},
  journal={arXiv preprint arXiv:2306.17422},
  year={2023}
}

@article{wang2023robuststate,
  title={Robuststate: Boosting fidelity of quantum state preparation via noise-aware variational training},
  author={Wang, Hanrui and Liu, Yilian and Liu, Pengyu and Gu, Jiaqi and Li, Zirui and Liang, Zhiding and Cheng, Jinglei and Ding, Yongshan and Qian, Xuehai and Shi, Yiyu and others},
  journal={arXiv preprint arXiv:2311.16035},
  year={2023}
}

@inproceedings{gosset2026quantum,
  title={Quantum state preparation with optimal T-count},
  author={Gosset, David and Kothari, Robin and Wu, Kewen},
  booktitle={Proceedings of the 2026 Annual ACM-SIAM Symposium on Discrete Algorithms (SODA)},
  pages={3378--3406},
  year={2026},
  organization={SIAM}
}

@article{araujo2021divide,
  title={A divide-and-conquer algorithm for quantum state preparation},
  author={Araujo, Israel F and Park, Daniel K and Petruccione, Francesco and da Silva, Adenilton J},
  journal={Scientific reports},
  volume={11},
  number={1},
  pages={6329},
  year={2021},
  publisher={Nature Publishing Group UK London}
}

@article{rofougaran2025encoding,
  title={Encoding proteins as quantum states with approximate quantum state preparation by iterated sparse state preparation},
  author={Rofougaran, Rod and Wang, Ralph and Ajagekar, Akshay and You, Fengqi},
  journal={Quantum Science and Technology},
  volume={10},
  number={2},
  pages={025029},
  year={2025},
  publisher={IOP Publishing}
}

@inproceedings{Martyniuk_2024,
   title={Quantum Architecture Search: A Survey},
   booktitle={2024 IEEE International Conference on Quantum Computing and Engineering (QCE)},
   publisher={IEEE},
   author={Martyniuk, Darya and Jung, Johannes and Paschke, Adrian},
   year={2024},
   month=Sept, pages={1695–1706} }

@article{Leone_2024,
   title={On the practical usefulness of the Hardware Efficient Ansatz},
   volume={8},
   ISSN={2521-327X},
   journal={Quantum},
   publisher={Verein zur Forderung des Open Access Publizierens in den Quantenwissenschaften},
   author={Leone, Lorenzo and Oliviero, Salvatore F.E. and Cincio, Lukasz and Cerezo, M.},
   year={2024},
   month=July, pages={1395} 
}

@inproceedings{belli2025,
  title={Srbb-based quantum state preparation},
  author={Belli, Giacomo and Mordacci, Marco and Amoretti, Michele},
  booktitle={Proceedings of the 22nd ACM International Conference on Computing Frontiers},
  pages={172--175},
  year={2025}
}

@INPROCEEDINGS{belli2024,
  author={Belli, Giacomo and Mordacci, Marco and Amoretti, Michele},
  booktitle={2024 IEEE International Conference on Quantum Computing and Engineering (QCE)}, 
  title={A Scalable Quantum Neural Network for Approximate Unitary Synthesis}, 
  year={2024},
  volume={02},
  number={},
  pages={49-54}}

@article{Belli_2026,
   title={A Novel Single-Layer Quantum Neural Network for Approximate SRBB-Based Unitary Synthesis},
   volume={10},
   ISSN={2521-327X},
   journal={Quantum},
   publisher={Verein zur Forderung des Open Access Publizierens in den Quantenwissenschaften},
   author={Belli, Giacomo and Mordacci, Marco and Amoretti, Michele},
   year={2026},
   month=Mar, pages={2034} 
}

@INPROCEEDINGS{mordacci2025,
  author={Mordacci, Marco and Amoretti, Michele},
  booktitle={2025 IEEE International Conference on Quantum Computing and Engineering (QCE)}, 
  title={Impact of Single Rotations and Entanglement Topologies in Quantum Neural Networks}, 
  year={2025},
  volume={02},
  number={},
  pages={314-319}
}

@article{IlarioCorrer_2025,
year = {2024},
month = {oct},
publisher = {IOP Publishing},
volume = {10},
number = {1},
pages = {015008},
author = {Ilário Correr, Guilherme and Medina, Ivan and Azado, Pedro C and Drinko, Alexandre and Soares-Pinto, Diogo O},
title = {Characterizing randomness in parameterized quantum circuits through expressibility and average entanglement},
journal = {Quantum Science and Technology}
}

@INPROCEEDINGS{sarkar,
  author={Sarkar, Rohit Sarma and Adhikari, Bibhas},
  booktitle={2023 IEEE International Conference on Quantum Computing and Engineering (QCE)}, 
  title={Scalable Quantum Circuits for N-Qubit Unitary Matrices}, 
  year={2023},
  volume={01},
  number={},
  pages={1078-1088}
}

@misc{patel2024curriculumreinforcementlearningquantum,
      title={Curriculum reinforcement learning for quantum architecture search under hardware errors}, 
      author={Yash J. Patel and Akash Kundu and Mateusz Ostaszewski and Xavier Bonet-Monroig and Vedran Dunjko and Onur Danaci},
      year={2024},
      eprint={2402.03500},
      archivePrefix={arXiv},
      primaryClass={quant-ph},
      url={https://arxiv.org/abs/2402.03500}, 
}

@article{ostaszewski2021reinforcement,
  title={Reinforcement learning for optimization of variational quantum circuit architectures},
  author={Ostaszewski, Mateusz and Trenkwalder, Lea M and Masarczyk, Wojciech and Scerri, Eleanor and Dunjko, Vedran},
  journal={Advances in neural information processing systems},
  volume={34},
  pages={18182--18194},
  year={2021}
}

@misc{kuo2021quantumarchitecturesearchdeep,
      title={Quantum Architecture Search via Deep Reinforcement Learning}, 
      author={En-Jui Kuo and Yao-Lung L. Fang and Samuel Yen-Chi Chen},
      year={2021},
      eprint={2104.07715},
      archivePrefix={arXiv},
      primaryClass={quant-ph},
      url={https://arxiv.org/abs/2104.07715}, 
}

@article{Zhu2023QuantumAS,
  title={Quantum architecture search via truly proximal policy optimization},
  author={Xianchao Zhu and Xiaokai Hou},
  journal={Scientific Reports},
  year={2023},
  volume={13},
  url={https://doi.org/10.1038/s41598-023-32349-2}
}

@misc{rattew2020domainagnosticnoiseresistanthardwareefficientevolutionary,
      title={A Domain-agnostic, Noise-resistant, Hardware-efficient Evolutionary Variational Quantum Eigensolver}, 
      author={Arthur G. Rattew and Shaohan Hu and Marco Pistoia and Richard Chen and Steve Wood},
      year={2020},
      eprint={1910.09694},
      archivePrefix={arXiv},
      primaryClass={quant-ph},
      url={https://arxiv.org/abs/1910.09694}, 
}

@article{PhysRevApplied.16.044039,
  title = {Markovian Quantum Neuroevolution for Machine Learning},
  author = {Lu, Zhide and Shen, Pei-Xin and Deng, Dong-Ling},
  journal = {Phys. Rev. Appl.},
  volume = {16},
  issue = {4},
  pages = {044039},
  numpages = {8},
  year = {2021},
  month = {Oct},
  publisher = {American Physical Society},
  url = {https://link.aps.org/doi/10.1103/PhysRevApplied.16.044039}
}

@article{Zhang_2022,
url = {https://doi.org/10.1088/2058-9565/ac87cd},
year = {2022},
month = {aug},
publisher = {IOP Publishing},
volume = {7},
number = {4},
pages = {045023},
author = {Zhang, Shi-Xin and Hsieh, Chang-Yu and Zhang, Shengyu and Yao, Hong},
title = {Differentiable quantum architecture search},
journal = {Quantum Science and Technology}
}

@misc{duong2022quantumneuralarchitecturesearch,
      title={Quantum Neural Architecture Search with Quantum Circuits Metric and Bayesian Optimization}, 
      author={Trong Duong and Sang T. Truong and Minh Tam and Bao Bach and Ju-Young Ryu and June-Koo Kevin Rhee},
      year={2022},
      eprint={2206.14115},
      archivePrefix={arXiv},
      primaryClass={quant-ph},
      url={https://arxiv.org/abs/2206.14115}, 
}

@ARTICLE{10186883,
  author={Selig, Patrick and Murphy, Niall and Redmond, David and Caton, Simon},
  journal={IEEE Access}, 
  title={DeepQPrep: Neural Network Augmented Search for Quantum State Preparation}, 
  year={2023},
  volume={11},
  number={},
  pages={76388-76402}
}

@INPROCEEDINGS{10821312,
  author={Altmann, Philipp and Stein, Jonas and Kölle, Michael and Bärligea, Adelina and Zorn, Maximilian and Gabor, Thomas and Phan, Thomy and Feld, Sebastian and Linnhoff-Popien, Claudia},
  booktitle={2024 IEEE International Conference on Quantum Computing and Engineering (QCE)}, 
  title={Challenges for Reinforcement Learning in Quantum Circuit Design}, 
  year={2024},
  volume={01},
  number={},
  pages={1600-1610}
}

@INPROCEEDINGS{11250254,
  author={Barta, Daniel and Martyniuk, Darya and Jung, Johannes and Paschke, Adrian},
  booktitle={2025 IEEE International Conference on Quantum Computing and Engineering (QCE)}, 
  title={Leveraging Diffusion Models for Parameterized Quantum Circuit Generation}, 
  year={2025},
  volume={01},
  number={},
  pages={1633-1639}
}

@article{Creevey2023GASP,
  author    = {Creevey, F. M. and Hill, C. D. and Hollenberg, L. C. L.},
  title     = {GASP: a genetic algorithm for state preparation on quantum computers},
  journal   = {Scientific Reports},
  volume    = {13},
  pages     = {11956},
  year      = {2023}
}

@article{rapp2025reinforcement,
  title={Reinforcement learning-based architecture search for quantum machine learning},
  author={Rapp, Frederic and Kreplin, David A and Huber, Marco F and Roth, Marco},
  journal={Machine Learning: Science and Technology},
  volume={6},
  number={1},
  pages={015041},
  year={2025},
  publisher={IOP Publishing}
}

@inproceedings{kolle2025evaluating,
  title={Evaluating Mutation Techniques in Genetic-Algorithm-Based Quantum Circuit Synthesis},
  author={K{\"o}lle, Michael and Bintener, Tom and Zorn, Maximilian and Stenzel, Gerhard and S{\"u}nkel, Leo and Gabor, Thomas and Linnhoff-Popien, Claudia},
  booktitle={Proceedings of the Genetic and Evolutionary Computation Conference},
  pages={907--915},
  year={2025}
}

@book{sutton1998reinforcement,
  title={Reinforcement learning: An introduction},
  author={Sutton, Richard S and Barto, Andrew G and others},
  volume={1},
  number={1},
  year={1998},
  publisher={MIT press Cambridge}
}

@article{konda1999actor,
  title={Actor-critic algorithms},
  author={Konda, Vijay and Tsitsiklis, John},
  journal={Advances in neural information processing systems},
  volume={12},
  year={1999}
}

@article{schulman2017proximal,
  title={Proximal policy optimization algorithms},
  author={Schulman, John and Wolski, Filip and Dhariwal, Prafulla and Radford, Alec and Klimov, Oleg},
  journal={arXiv preprint arXiv:1707.06347},
  year={2017}
}

@article{bergholm2018pennylane,
  title={Pennylane: Automatic differentiation of hybrid quantum-classical computations},
  author={Bergholm, Ville and Izaac, Josh and Schuld, Maria and Gogolin, Christian and Ahmed, Shahnawaz and Ajith, Vishnu and Alam, M Sohaib and Alonso-Linaje, Guillermo and AkashNarayanan, Bharath and Asadi, Ali and others},
  journal={arXiv preprint arXiv:1811.04968},
  year={2018}
}

@article{vznidarivc2008optimal,
  title={Optimal number of controlled-NOT gates to generate a three-qubit state},
  author={{\v{Z}}nidari{\v{c}}, Marko and Giraud, Olivier and Georgeot, Bertrand},
  journal={Physical Review A—Atomic, Molecular, and Optical Physics},
  volume={77},
  number={3},
  pages={032320},
  year={2008},
  publisher={APS}
}

@article{giraud2009quantum,
  title={Quantum circuit for three-qubit random states},
  author={Giraud, Olivier and {\v{Z}}nidari{\v{c}}, Marko and Georgeot, Bertrand},
  journal={Physical Review A—Atomic, Molecular, and Optical Physics},
  volume={80},
  number={4},
  pages={042309},
  year={2009},
  publisher={APS}
}

@article{cruz2019efficient,
  title={Efficient quantum algorithms for GHZ and W states, and implementation on the IBM quantum computer},
  author={Cruz, Diogo and Fournier, Romain and Gremion, Fabien and Jeannerot, Alix and Komagata, Kenichi and Tosic, Tara and Thiesbrummel, Jarla and Chan, Chun Lam and Macris, Nicolas and Dupertuis, Marc-Andr{\'e} and others},
  journal={Advanced Quantum Technologies},
  volume={2},
  number={5-6},
  pages={1900015},
  year={2019},
  publisher={Wiley Online Library}
}

@article{williams1992simple,
  title={Simple statistical gradient-following algorithms for connectionist reinforcement learning},
  author={Williams, Ronald J},
  journal={Machine learning},
  volume={8},
  number={3},
  pages={229--256},
  year={1992},
  publisher={Springer}
}

@article{huang2020closer,
  title={A closer look at invalid action masking in policy gradient algorithms},
  author={Huang, Shengyi and Onta{\~n}{\'o}n, Santiago},
  journal={arXiv preprint arXiv:2006.14171},
  year={2020}
}

@inproceedings{bartschi2022short,
  title={Short-depth circuits for Dicke state preparation},
  author={B{\"a}rtschi, Andreas and Eidenbenz, Stephan},
  booktitle={2022 IEEE International Conference on Quantum Computing and Engineering (QCE)},
  pages={87--96},
  year={2022},
  organization={IEEE}
}

@article{stenzel2026reinforcement,
  title={Reinforcement learning for parameterized quantum state preparation: A comparative study},
  author={Stenzel, Gerhard and Debelic, Isabella and K{\"o}lle, Michael and Rohe, Tobias and S{\"u}nkel, Leo and Hager, Julian and Linnhoff-Popien, Claudia},
  journal={arXiv preprint arXiv:2602.16523},
  year={2026}
}

@article{kolle2024reinforcement,
  title={A reinforcement learning environment for directed quantum circuit synthesis},
  author={K{\"o}lle, Michael and Schubert, Tom and Altmann, Philipp and Zorn, Maximilian and Stein, Jonas and Linnhoff-Popien, Claudia},
  journal={arXiv preprint arXiv:2401.07054},
  year={2024}
}

@article{mordacci2025quantum,
  title={Quantum State Preparation with the QNN-based SRBB Algorithm},
  author={Mordacci, Marco and Belli, Giacomo and Amoretti, Michele},
  journal={arXiv e-prints},
  pages={arXiv preprint arXiv:2503.13647},
  year={2025}
}

@article{ballarin2511efficient,
  title={Efficient quantum state preparation of multivariate functions using tensor networks (2025)},
  author={Ballarin, M and Garc{\i}a-Ripoll, JJ and Hayes, D and Lubasch, M},
  journal={arXiv preprint arXiv:2511.15674}
}

@article{mordacci2026approximate,
  title={Approximate Quantum State Preparation Through Proximal Policy Optimization},
  author={Mordacci, Marco and Amoretti, Michele},
  journal={arXiv preprint arXiv:2607.21121},
  year={2026}
}

@inproceedings{bengio2009curriculum,
  title={Curriculum learning},
  author={Bengio, Yoshua and Louradour, J{\'e}r{\^o}me and Collobert, Ronan and Weston, Jason},
  booktitle={Proceedings of the 26th annual international conference on machine learning},
  pages={41--48},
  year={2009}
}

@article{narvekar2020curriculum,
  title={Curriculum learning for reinforcement learning domains: A framework and survey},
  author={Narvekar, Sanmit and Peng, Bei and Leonetti, Matteo and Sinapov, Jivko and Taylor, Matthew E and Stone, Peter},
  journal={Journal of Machine Learning Research},
  volume={21},
  number={181},
  pages={1--50},
  year={2020}
}

@article{raffin2021stable,
  title={Stable-baselines3: Reliable reinforcement learning implementations},
  author={Raffin, Antonin and Hill, Ashley and Gleave, Adam and Kanervisto, Anssi and Ernestus, Maximilian and Dormann, Noah},
  journal={Journal of machine learning research},
  volume={22},
  number={268},
  pages={1--8},
  year={2021}
}

@software{Araujo_Quantum_computing_library_2023,
author = {Araujo, Israel F. and Araújo, Ismael C. S. and da Silva, Leon D. and Blank, Carsten and da Silva, Adenilton J.},
month = feb,
title = {{Quantum computing library}},
url = {https://github.com/qclib/qclib},
version = {0.0.21},
year = {2023}
}

\nocite{*}

\end{document}